\documentclass[aps,prx,twocolumn,superscriptaddress,longbibliography]{revtex4-1}

\usepackage[hidelinks]{hyperref}

\usepackage{physics}
\usepackage{balance}
\usepackage{suffix}
\usepackage{mathtools}
\usepackage[utf8]{inputenc}
\usepackage{booktabs}
\usepackage{cases}
\usepackage[multiple]{footmisc}
\usepackage{dcolumn}
\usepackage{color,soul}
\usepackage{rotating}
\usepackage{perpage}
\usepackage{siunitx}
\usepackage{xcolor}
\definecolor{darkcyan}{RGB}{0,139,139}
\hypersetup{
	colorlinks,
	linkcolor={red},
	citecolor={blue},
	urlcolor={blue}
}
\usepackage{soul}
\usepackage{amsmath}
\usepackage{tikz}
\usepackage[T1]{fontenc}
\usepackage{etoolbox}
\usepackage{graphics}
\usepackage{siunitx}
\usepackage{float}	
\usepackage{collref}
\usepackage{multirow}
\usepackage{mathtools}
\usepackage{bm}
\usepackage{url}
\usepackage{pifont}
\usepackage{balance}

\usepackage{amssymb}
\usepackage{mathtools}
\usepackage{amsmath}
\usepackage{bm}
\usepackage{siunitx}
\usepackage{graphicx}
\usepackage{float}
\usepackage{multirow}
\usepackage{booktabs}
\usepackage{tikz}
\usepackage{tikz-3dplot}
\usepackage{pgfplots}
\pgfplotsset{compat=1.18}

\usepackage{tikz}
\usepackage{tikz-3dplot}
\usepackage{accents}

\makeatletter
\newcommand{\doublewidetilde}[1]{{%
		\mathpalette\double@widetilde{#1}%
}}
\newcommand{\double@widetilde}[2]{%
	\sbox\z@{$\m@th#1\widetilde{#2}$}%
	\ht\z@=.9\ht\z@
	\widetilde{\box\z@}%
}
\makeatother

\newcommand{\cmark}{\textcolor{green!60!black}{\large\ding{52}}}
\newcommand{\xmark}{\textcolor{red}{\large\ding{56}}}

\definecolor{darkcyan}{RGB}{0,139,139} 

\usepackage{etoolbox,lipsum}

\begin{document}
	\addtocontents{toc}{\protect\setcounter{tocdepth}{-10}}
	
	\title{Optopiezo-anomalous Hall effect: Diagnosing altermagnets}
	\author{Mohsen Yarmohammadi}
	\email{mohsen.yarmohammadi@georgetown.edu}
	\address{Department of Physics, Georgetown University, Washington DC 20057, USA}
	\author{James K. Freericks}
	\email{james.freericks@georgetown.edu}
	\address{Department of Physics, Georgetown University, Washington DC 20057, USA}
	\author{Jairo Sinova}
	\email{sinova@uni-mainz.de}
	\affiliation{Institute of Physics, Johannes Gutenberg-University Mainz, Staudingerweg 7, Mainz 55128, Germany}
	\affiliation{Department of Physics, Texas A$\&$M University, College Station, Texas 77843-4242, USA}
	\date{\today}
	
	\begin{abstract}
		Beyond ARPES, distinguishing a two-dimensional $d$-wave altermagnet from a collinear antiferromagnet remains a challenge: both have zero net magnetization, and with an out-of-plane N\'eel vector neither shows an anomalous Hall effect, so transport alone cannot separate them. We propose here a new optically switched, piezo-electrically read-out fingerprint of altermagnetism, termed optopiezo-anomalous Hall effect (OPAHE). We show that in
        a Rashba film pumped by phase-locked light at frequencies $\omega$ and $2\omega$, a shear strain changes the Hall voltage of a current-carrying sample. In a continuum model, at leading order in $1/\omega$, the two-frequency light switches on the OPAHE in the $d$-wave altermagnet and leaves it zero in the antiferromagnet; in planar $g$- and $i$-wave altermagnets a single beam suffices. In an exact lattice model of the $d$-wave altermagnet, a single linearly polarized beam tilted from the crystal axes is enough, and the antiferromagnetic response vanishes exactly; under two frequencies the antiferromagnetic response is finite but smaller than the altermagnetic one by about the ratio of photon energy to bandwidth. Unlike the nonlinear Hall signal of a Berry-curvature dipole, the OPAHE is linear in the current and locked to the strain and to the optical pumping. 
	\end{abstract}
	\maketitle
	{\allowdisplaybreaks
		
		\noindent Altermagnets (AMs) are collinear magnets with zero net magnetization and $d$-, $g$- or $i$-wave spin splitting in momentum space~\cite{PhysRevX.12.031042,PhysRevX.12.040501,PhysRevX.12.011028,doi:10.1126/sciadv.aaz8809,Bai2024review,Jungwirth2025}. Photoemission has imaged their spin-split bands~\cite{Krempasky2024,Reimers2024,Jiang2025,Zhang2025RbVTeO}, but unambiguous electrical signatures are harder to find. The anomalous Hall effect (AHE)~\cite{RevModPhys.82.1539} appears only for some orientations of the N\'eel vector, because the orientation fixes the magnetic point group~\cite{doi:10.1126/sciadv.aaz8809,Smejkal2022NRM,PhysRevX.12.040501}: in thin film RuO$_2$ it needs a N\'eel vector tilted from the [001] easy axis towards [110]~\cite{Feng2022,Tschirner2023}, and it is observed at remanence in MnTe films~\cite{GonzalezBetancourt2023} and in Mn$_5$Si$_3$~\cite{Reichlova2024}.
		
		In a monolayer or ultrathin $d$-wave AM with the N\'eel vector perpendicular to the plane, the Berry curvature is multipolar and the net anomalous Hall conductivity vanishes~\cite{doi:10.1126/sciadv.aaz8809,PhysRevB.111.184408,3vw7-vrkj,smolenski2025straintunabilitymultipolarberrycurvature,li2026electronichallviscosityhidden,jang2026anomaloushallviscosityaltermagnets}. Hence in this case the Hall transport does not distinguish an AM from a compensated collinear antiferromagnet (AFM), whose opposite-spin sublattices are related by a translation or by inversion combined with time reversal, and whose AHE vanishes for any N\'eel-vector orientation. 
        We seek therefore a response that is zero in the AFM but not in the AM.
		
	   A strain-induced transport effect is a natural candidate. It can drive transitions between AFM and AM order~\cite{r7mn-yklk,davoudiniya2026strainstabilizedaltermagnetismconductivityanisotropy}, induce piezomagnetism~\cite{PhysRevMaterials.8.L041402,bell2026orbitalpiezomagneticpolarizabilitypure}, activate spin-splitter currents~\cite{8zlt-mlms} and rotate the N\'eel vector~\cite{liebmanpelaez2026straincontinuouslyrotatesneel}. A static strain produces an elasto-AHE~\cite{PhysRevB.111.184408,smolenski2025straintunabilitymultipolarberrycurvature}, and a time-dependent strain probes the electronic Hall viscosity (EHV), the non-dissipative stress response that is odd under time reversal~\cite{PhysRevLett.75.697,PhysRevB.79.045308,PhysRevB.86.245309,doi:10.1126/science.aau0685}, recently studied in AMs~\cite{3vw7-vrkj,li2026electronichallviscosityhidden,jang2026anomaloushallviscosityaltermagnets}. Symmetry, however, blocks the useful channels. In a pristine 2D $d_{x^2-y^2}$ AM the linear EHV is locked to opposite values for the two normal strains, $\eta^{(1)}_{xxz}=-\eta^{(1)}_{yyz}$, and vanishes for shear, $\eta^{(1)}_{xyz}=0$, and every nonlinear component driven by a DC field vanishes, $\eta^{(2)}_{\gamma\delta za}=0$. A static strain also cannot be switched off, so any allowed signal sits on a permanent background.
		
		Light can act as the switch. Optical driving reshapes Berry curvature without deforming the lattice~\cite{PhysRevB.79.081406,Lindner2011,PhysRevB.84.235108,doi:10.1126/science.1239834,Bukov2015,Eckardt_2015,annurev-conmatphys-031218-013423,McIver2020,Rudner2020}, and Floquet engineering of AMs has been proposed to tailor their spin splitting, magnetic interactions and Hall responses~\cite{k3xb-8pts,wnqs-3djt,maryam2026lightinducedtopologicalphasetransitions,yu2026tunableoddparityspinsplittings,yarmohammadi2026floquetinducedanisotropicmagnetoresistanceanomalous,yarmohammadi2026giantperpendicularedelsteinpolarization,FloquetSpinGroup2026}. Circularly polarized light, and linearly polarized light along a crystal axis, however, keep the symmetries that protect the nulls above. Neither strain nor such light alone separates the AM from the AFM.
		
		Here we combine the two. We introduce the \textit{optopiezo-anomalous Hall effect (OPAHE)}, $\partial\sigma_{xy}/\partial u_{\gamma\delta}$, the change of the Hall conductivity of the light-driven bands under strain: a current-carrying film pumped by bichromatic ($\omega$--$2\omega$) light~\cite{yarmohammadi2026efficienttwocolorfloquetcontrol,yu2026tunableoddparityspinsplittings,yarmohammadi2026floquetinducedanisotropicmagnetoresistanceanomalous,yarmohammadi2026giantperpendicularedelsteinpolarization} develops a Hall voltage that follows a slow shear strain (Fig.~\ref{fig:schematic}). Our main results are: (i) In a continuum Rashba AM the shear OPAHE is zero without light and under any single beam, and the $\omega$--$2\omega$ interference switches it on; at leading order in $1/\omega$ it stays zero in AFMs and ferromagnets (FMs), and its nodes in the optical phase are fixed by the two light-induced in-plane fields. (ii) An exact lattice Floquet calculation adds a second, simpler route: one linear beam tilted from the crystal axes gives a shear OPAHE in the AM and exactly zero in the AFM; under two colors the lattice AFM response is finite but smaller by about $\hbar\omega$ over the bandwidth. (iii) In planar $g$-wave AMs (and $i$-wave AMs, Supplementary Note~\ref{snote:gi}) one linear beam suffices, because the drive converts the exchange into a $d$-wave component~\cite{yarmohammadi2026giantperpendicularedelsteinpolarization}. (iv) The same light activates the shear and nonlinear EHV and the Berry-curvature dipole of the nonlinear Hall effect~\cite{PhysRevLett.115.216806,Ma2019,Kang2019}, also discussed in AMs~\cite{Han2025MNLHE}; in the $d$-wave AM the dipole obeys the same rule, but its signal is quadratic in the current and stays zero in $g$-wave AMs under one beam.
		
		We focus on the two-frequency route because it works at leading order for any band, including the simplest parabolic one, and carries a phase-locked fingerprint. Unlike the phonon Hall viscosity~\cite{Barkeshli2012}, an always-on acoustic probe of insulating AMs~\cite{jang2026anomaloushallviscosityaltermagnets}, the OPAHE is an electrical, switchable (pump on versus off) and phase-locked test for metallic AMs.
		
		\section*{Results}\label{sec:results}
		\subsection*{Symmetry nulls of a Rashba altermagnet}\label{sec:nulls}
		We model a 2D AM with Rashba spin-orbit coupling (RSOC)~\cite{BychkovRashba1984,Manchon2015} and $d$-wave exchange~\cite{PhysRevX.12.031042,PhysRevB.108.224421}. In the spin basis $\boldsymbol{\sigma}=(\sigma_x,\sigma_y,\sigma_z)$, 
		\begin{equation}\label{eq_1}
			H_0(\mathbf{k})=\frac{\hbar^2\mathbf{k}^2}{2m_e}\sigma_0+\lambda\left(k_x\sigma_y-k_y\sigma_x\right)+M^d_{\mathbf{k}}\sigma_z\,,
		\end{equation}
		with band mass $m_e$, RSOC strength $\lambda$ and $M^d_{\mathbf{k}}=\frac{\hbar^2}{2m_e}[M_{1g}(k_x^2-k_y^2)+2M_{2g}k_xk_y]$, where $M_{1g}$ and $M_{2g}$ encode the $d_{x^2-y^2}$ and $d_{xy}$ symmetries. The same Rashba-altermagnet model was used in Refs.~\cite{PhysRevB.110.054427,k3xb-8pts,jqg2-fpk3,yarmohammadi2026efficienttwocolorfloquetcontrol,yarmohammadi2026floquetinducedanisotropicmagnetoresistanceanomalous}. RSOC is odd in $\mathbf{k}$ and breaks inversion, while $M^d_{\mathbf{k}}$ is even. Replacing $M^d_{\mathbf{k}}$ by zero gives our AFM reference (a collinear AFM whose opposite-spin sublattices are related by a translation or by inversion, so that its bands carry no exchange splitting) and by a constant $M_0$ gives an FM. The exchange couples to $\sigma_z$, so the N\'eel vector (the magnetization for the FM) is perpendicular to the plane, as in the layered metallic $d$-wave AM KV$_2$Se$_2$O, whose moments point along $c$~\cite{Jiang2025}.\begin{figure}[t]
			\centering
			\includegraphics[width=1\linewidth]{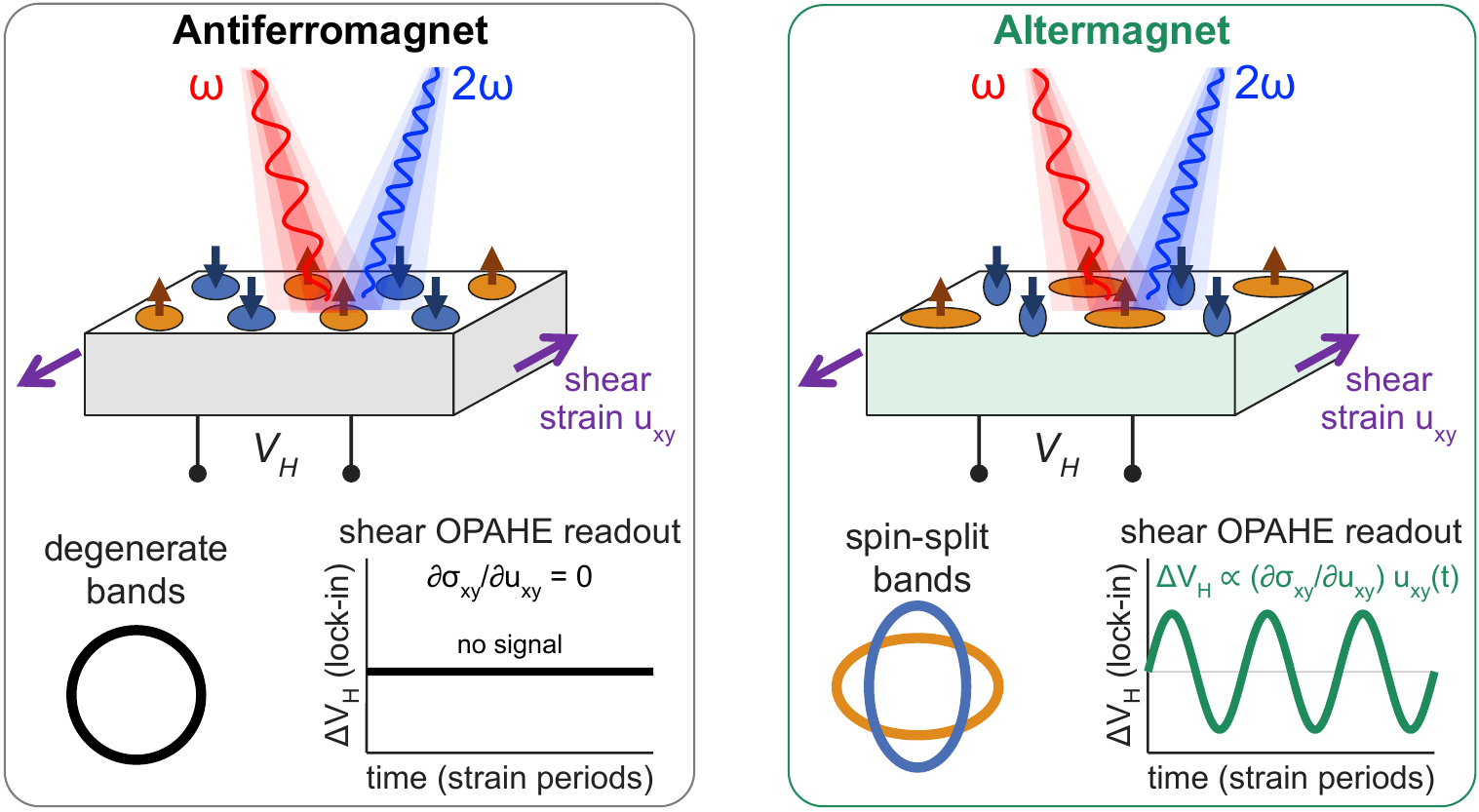}
			\caption{\textbf{Distinguishing an AM from an AFM by the introduced OPAHE.} A Rashba AM film is pumped by phase-locked light at $\omega$ and $2\omega$ while a slow shear strain $u_{xy}(t)$ is applied. In the AM the drive-induced in-plane fields give $\partial\sigma_{xy}/\partial u_{xy}\neq0$, so the Hall voltage at fixed current is $\Delta V_H\propto(\partial\sigma_{xy}/\partial u_{xy})\,u_{xy}(t)$. In the AFM this response vanishes at $\mathcal{O}(\omega^{-1})$ in the continuum model and, on the lattice, stays smaller than in the AM by about $\hbar\omega$/bandwidth. Traces are illustrative.}
			\label{fig:schematic}
		\end{figure}
		
		For $M_{2g}=0$, $H_0$ breaks time reversal $\mathcal{T}$ but keeps $C_{4z}\mathcal{T}$, $M_x\mathcal{T}$, $M_y\mathcal{T}$ ($M_{x,y}$: $x\to-x$, $y\to-y$) and their product $C_{2z}=(M_x\mathcal{T})(M_y\mathcal{T})$~\cite{PhysRevX.12.031042}. These symmetries create the nulls: $C_{4z}\mathcal{T}$ forces $\sigma_{xy}=0$~\cite{doi:10.1126/sciadv.aaz8809,Smejkal2022NRM} (an in-plane N\'eel vector would instead keep $C_{2z}\mathcal{T}$, which also forces $\sigma_{xy}=0$ in 2D; we restrict ourselves to the out-of-plane case) and locks the longitudinal strain derivatives of $\sigma_{xy}$~\cite{PhysRevB.111.184408} and the longitudinal Hall viscosity~\cite{3vw7-vrkj,jang2026anomaloushallviscosityaltermagnets} to opposite values; $M_x\mathcal{T}$ and $M_y\mathcal{T}$ forbid the shear responses; and $C_{2z}$ forbids the nonlinear EHV. A rotated $d_{xy}$ phase merely exchanges longitudinal and shear components.
		
		\subsection*{Bichromatic driving removes the protection}\label{sec:drive}
		We drive the AM with an off-resonant bichromatic field~\cite{Neufeld2019,Merboldt2024,yarmohammadi2026efficienttwocolorfloquetcontrol,yu2026tunableoddparityspinsplittings,yarmohammadi2026floquetinducedanisotropicmagnetoresistanceanomalous,yarmohammadi2026giantperpendicularedelsteinpolarization} with circularly polarized fundamental and linearly polarized second harmonic~(bi-circularly-linearly polarized light, BCLPL),
		\begin{align}\label{eq_A}
			\mathbf{A}(t)={} &\mathcal{A}_1\big(\cos\omega t\,\hat x+c\sin\omega t\,\hat y\big)\notag \\ {} &+\mathcal{A}_2\cos(2\omega t+\phi)\big(\cos\psi\,\hat x+\sin\psi\,\hat y\big),
		\end{align}
		where $c=\pm1$ is the helicity of the circular beam, $\phi$ the relative phase and $\psi$ the polarization angle of the second harmonic. We quote peak fields $\mathcal{E}_i=\omega\mathcal{A}_i$ (the true peak of the $2\omega$ beam is $2\mathcal{E}_2$) and drive strengths $\xi_i=e\mathcal{A}_i/\hbar k_F$, with $\xi\equiv\xi_1$. Coupling through the Peierls substitution $\mathbf{k}\to\mathbf{k}+e\mathbf{A}/\hbar$  and expanding in $1/\omega$ (Magnus)~\cite{Bukov2015,Eckardt_2015}, the static effective Hamiltonian is $H_{\rm eff}=h_0\sigma_0+\mathbf{h}\cdot\boldsymbol{\sigma}$ with
		\begin{subequations}\label{eq_eff_compact}
			\begin{align}
				h_0={} &\frac{\hbar^2\mathbf{k}^2}{2m_e}+\delta_0\,,\qquad
				h_x=-\lambda k_y+\delta_x\,,\\
				h_y={} &\lambda k_x+\delta_y\,,\qquad h_z=M^d_{\mathbf{k}}+\delta_z\,.
			\end{align}
		\end{subequations}Here $\delta_0=e^2(2\mathcal{A}_1^2+\mathcal{A}_2^2)/4m_e$ is a uniform Stark shift; $\delta_z$ contains a helicity term $\propto c\lambda^2\mathcal{A}_1^2/\omega$ that breaks $\mathcal{T}$ and an $\mathcal{A}_2^2$ term that depends on $\psi$; and $\delta_{x,y}=\mathcal{O}(\lambda\mathcal{A}_1^2/\omega)$ contain momentum-linear terms that renormalize the Rashba coupling anisotropically and, from the $\omega$--$2\omega$ interference, \emph{constant} in-plane fields $\bar h_{x,y}\propto\mathcal{A}_1^2\mathcal{A}_2$ that tilt with $\phi$ and $\psi$~\cite{yarmohammadi2026efficienttwocolorfloquetcontrol,yarmohammadi2026giantperpendicularedelsteinpolarization}. The exact expressions are in Methods.
		
		The momentum-linear terms and the $\sigma_z$ masses break $C_{4z}\mathcal{T}$ but keep $M_{x,y}\mathcal{T}$ and $C_{2z}$. The constant fields $\bar h_x\sigma_x$ and $\bar h_y\sigma_y$ break $M_x\mathcal{T}$ and $M_y\mathcal{T}$, and together break $C_{2z}$. Circularly polarized light, or linearly polarized light along a crystal axis, therefore unlocks only the longitudinal pair, while the interference of the two beams removes all three protections. A linear beam polarized away from the crystal axes breaks $M_x\mathcal{T}$ and $M_y\mathcal{T}$ by itself. In the parabolic model at first order in $1/\omega$ this produces no shear response, because the time average of such a beam only shifts constants and its harmonics are in phase, so the commutators vanish; this is why the two-color interference is required there. 
		
		Beyond that model a single off-axis beam also contributes through the non-parabolic band. The effect requires the AM exchange: the in-plane fields are proportional to $M_{1g},M_{2g}$, whereas a constant $\sigma_z$ has no Fourier harmonics and drops out of the $\mathcal{O}(\omega^{-1})$ commutators (Methods). The drive acts here as a symmetry switch, not as a perturbation that merely rescales an allowed response.\begin{figure*}[t]
			\centering
			\includegraphics[width=0.75\linewidth]{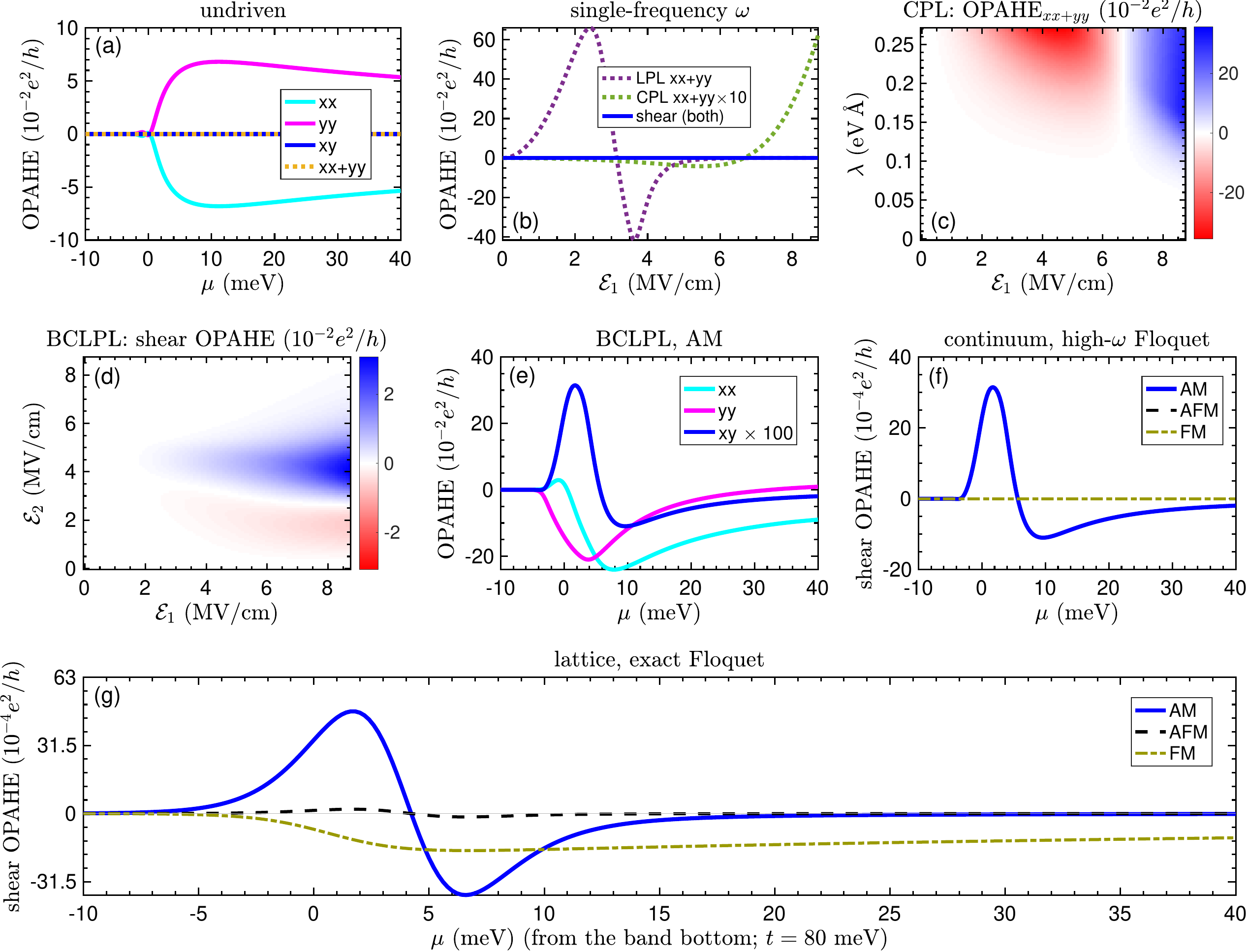}
			\caption{\textbf{OPAHE $\partial\sigma_{xy}/\partial u_{\gamma\delta}$ of a light-driven Rashba AM} (units of $e^2/h$ per unit strain; normal-strain components include the volumetric term $\sigma_{xy}$). (a) Undriven, versus $\mu$: locked normal-strain components and vanishing shear. (b) Single-frequency drive versus $\mathcal{E}_1$: longitudinal trace under LPL and CPL ($c=+1$; $\times10$), and the shear component, which is zero for both. (c) Trace under CPL versus $\mathcal{E}_1$ and $\lambda$. (d) Shear component under the two-frequency BCLPL drive versus $\mathcal{E}_1$ and $\mathcal{E}_2$. (e) Components versus $\mu$ under BCLPL at the working point ($\mathcal{E}_1=3.3$~MV/cm, $\mathcal{E}_2=0.55\,\mathcal{E}_1$); the shear component is multiplied by 100. (f) Shear OPAHE versus $\mu$ for the AM, the AFM (no exchange) and the FM (constant exchange $M_0=0.3E_F$) in the leading-order effective model; the AFM and FM curves are zero. (g) The same from the exact lattice Floquet calculation ($\hbar\omega=192t$, $\alpha=e\mathcal{E}_1a/\hbar \omega=0.2$ with lattice constant $a$); $\mu$ is measured from the band bottom and converted to meV with $t=80$~meV (Methods). Panels (a--f): $\hbar\omega=0.3$~eV, $E_F=20$~meV, $M_{1g}=0.8$, $\lambda=0.1$~eV\,\AA, $c=+1$, $\phi=\psi=\pi/3$; in (b--d) the density is held at its undriven value at $\mu=E_F$.} 
			\label{fig:scans}
		\end{figure*}
		
		Other $\omega$--$2\omega$ drives remove the protections in the same way: bilinear light gives a shear OPAHE $\propto\sin^2\phi$ that the phase cannot reverse, and bicircular light one $\propto c\sin2\phi$ without a polarization angle (Methods and Supplementary Note~\ref{snote:bcpl}). We use BCLPL because its circular fundamental perturbs the Fermi surface only weakly and $\psi$ adds a second handle [Fig.~\ref{fig:maps}(d--f)].
		
		\subsection*{The OPAHE is switched on by the $\omega$--$2\omega$ interference and an AM is separated from an AFM by a leading-order selection rule}\label{sec:opahe}
		The OPAHE is the strain derivative of the anomalous Hall conductivity~\cite{TKNN1982,Jungwirth2002,RevModPhys.82.1959,RevModPhys.82.1539} on the driven Floquet bands~\cite{PhysRevB.79.081406,PhysRevB.84.235108,Dehghani2014}. Under a uniform strain $u_{\gamma\delta}$ the momentum transforms as $k_\gamma\to k_\gamma-u_{\gamma\delta}k_\delta$~\cite{PhysRevB.86.245309,PhysRevB.111.184408}, so $\partial_{u_{\gamma\delta}}=-k_\gamma\partial_{k_\delta}$. In the rigid-band approximation,
		\begin{align}\label{eq_5}
			&{\rm OPAHE}_{\gamma \delta} = {}\frac{\partial\sigma_{xy}}{\partial u_{\gamma\delta}}=\delta_{\gamma\delta}\,\sigma_{xy}\notag \\ {}&-e^2\sum_n\int\frac{d^2\mathbf{k}}{(2\pi)^2}\,k_\gamma v^n_\delta\,\Omega^n_z\,\delta\big(E_F-\varepsilon_n\big),
		\end{align}
		where $\Omega^n_z$ and $v^n_\delta=\hbar^{-1}\partial_{k_\delta}\varepsilon_n$ are the Berry curvature and velocity of band $n$ with eigenenergy $\varepsilon_n$, $\sigma_{xy}=(e^2/\hbar)\sum_n\int\frac{d^2\mathbf{k}}{(2\pi)^2}\Omega^n_zf_0^n$, and the first (volumetric) term exists only for normal strain (derivation in Methods). For shear we take a symmetric strain $u_{xy}=u_{yx}$, so $\partial\sigma_{xy}/\partial u_{xy}$ is the sum of the $(\gamma\delta)=(xy)$ and $(yx)$ terms of Eq.~\eqref{eq_5}, with kernel $k_yv_x+k_xv_y$ (no sample rotation).
		
		Equation~\eqref{eq_5} is a Fermi-contour quantity: the Berry curvature weighted by the kinematic stress $k_\gamma v_\delta$, the same stress vertex that enters the Hall viscosity~\cite{PhysRevLett.75.697,PhysRevB.86.245309,3vw7-vrkj}. For a slow strain $u_{xy}(t)$, much slower than the drive and the scattering rate, the Hall current follows adiabatically and $\Delta V_H(t)\propto(\partial\sigma_{xy}/\partial u_{xy})\,u_{xy}(t)$ at fixed current, as in elastoresistance measurements with piezoelectric strain cells~\cite{PhysRevB.88.085113}. We use $\hbar\omega=0.3$~eV, $E_F=20$~meV ($k_F=0.0725\,\text{\AA}^{-1}$), $M_{1g}=0.8$, $\lambda=0.1$~eV\,\AA, $c=+1$ and $\phi=\psi=\pi/3$ unless stated otherwise, and call $\mathcal{E}_1=3.3$~MV/cm ($\xi=1.5$), $\mathcal{E}_2=0.55\,\mathcal{E}_1$ the working point (Methods). Everything is two-dimensional: $\mathbf{k}=(k_x,k_y)$, the strain is in plane ($u_{xx}$, $u_{yy}$, $u_{xy}$), the light arrives at normal incidence with in-plane fields, and $\sigma_{xy}$ is a sheet conductance.
		
		Figure~\ref{fig:scans} follows the OPAHE through the three stages of driving. Without light the normal-strain components are locked, $\partial\sigma_{xy}/\partial u_{xx}=-\partial\sigma_{xy}/\partial u_{yy}$, and the shear component vanishes at every $\mu$ [Fig.~\ref{fig:scans}(a)]. A single-frequency drive unlocks the pair and produces a finite trace, but the shear component stays exactly zero because $M_x\mathcal{T}$ and $M_y\mathcal{T}$ survive [Fig.~\ref{fig:scans}(b,c)]. Under linearly polarized light (LPL) the trace has a sharp feature where the drive-induced mass $e^2\mathcal{A}_1^2M_{1g}/4m_e$ in $h_z$ [Eq.~\eqref{eq:eff_blpl}, Methods] lifts the bottom of the upper Rashba band through the Fermi level. Under circularly polarized light (CPL) the trace is much smaller, because the helicity mass is of order $\lambda^2\mathcal{A}_1^2/\omega$, and it grows with $\lambda$ [Fig.~\ref{fig:scans}(c)].
		
		The two-frequency drive turns on the shear component [Fig.~\ref{fig:scans}(d)]. It changes sign as the second beam is strengthened, and at the working point it is negative and more than two orders of magnitude smaller than the normal-strain components [Fig.~\ref{fig:scans}(e)]. Its smallness is not the point of the shear channel: because it is forbidden in equilibrium, under single-frequency light and, at leading order, in the AFM and FM, it is a null measurement and not a small correction to a large background. It is largest near the band bottom and changes sign at slightly higher filling [Fig.~\ref{fig:scans}(e,f)].
		
		Replacing the $d$-wave exchange by none (AFM) or by a constant (FM) at the same Rashba coupling and drive leaves the shear OPAHE zero at $\mathcal{O}(\omega^{-1})$ in the parabolic model because the in-plane fields that break $M_x\mathcal{T}$, $M_y\mathcal{T}$ and $C_{2z}$ are proportional to the momentum-dependent exchange, whereas a constant $\sigma_z$ keeps all three symmetries for any $\mathcal{A}_{1,2}$, $\phi$ and $\psi$ (Methods).
		
		A finite shear OPAHE under $\omega$--$2\omega$ driving is therefore a signature of an AM (here a 2D $d$-wave AM with out-of-plane N\'eel vector). The numerics confirm this: under the same drive these three responses of the AFM and FM are zero to numerical accuracy, and their normal-strain OPAHE is a pure trace ($xx=yy$). The FM has a finite static Hall conductivity, so Hall transport already separates it from the AM.
		
		\subsection*{\texorpdfstring{Beyond the continuum model: lattice Floquet calculation}{Beyond the continuum model: lattice Floquet calculation}}\label{sec:latres}
		The selection rule above holds in the parabolic continuum model at first order in $1/\omega$. We therefore also performed an exact Floquet calculation on a square-lattice Rashba $d$-wave AM (hopping $t$, bandwidth $W=8t$, $\lambda=0.4t$, exchange $J_1=-0.5t$, $\mathcal{A}_2=0.55\mathcal{A}_1$, Peierls amplitude $\alpha=e\mathcal{A}_1a/\hbar$), which contains all orders in $1/\omega$ and in $\alpha$, with strain entering through the bond vectors and the Peierls phase and with the Fermi level held fixed under strain (Methods). The shear OPAHE vanishes with the drive off and for circular light alone, as $M_x\mathcal{T}$ and $M_y\mathcal{T}$ require (for the FM, $C_{4z}$ forbids it as well).
		
		Under the two-color drive at $\hbar\omega=192t$ ($\hbar\omega/W=24$) the lattice AM response has a line shape similar to the continuum result [Fig.~\ref{fig:scans}(g)]: it is positive near the band bottom, changes sign at slightly higher filling and then has a negative lobe. The AFM response is more than an order of magnitude smaller, and the FM response is finite and keeps one sign. The two calculations do not share a strain vertex, and the lattice response has a different origin, so this similarity is not intended to be a quantitative test of Eq.~\eqref{eq_5}.\begin{figure*}[t]
			\centering
			\includegraphics[width=0.87\linewidth]{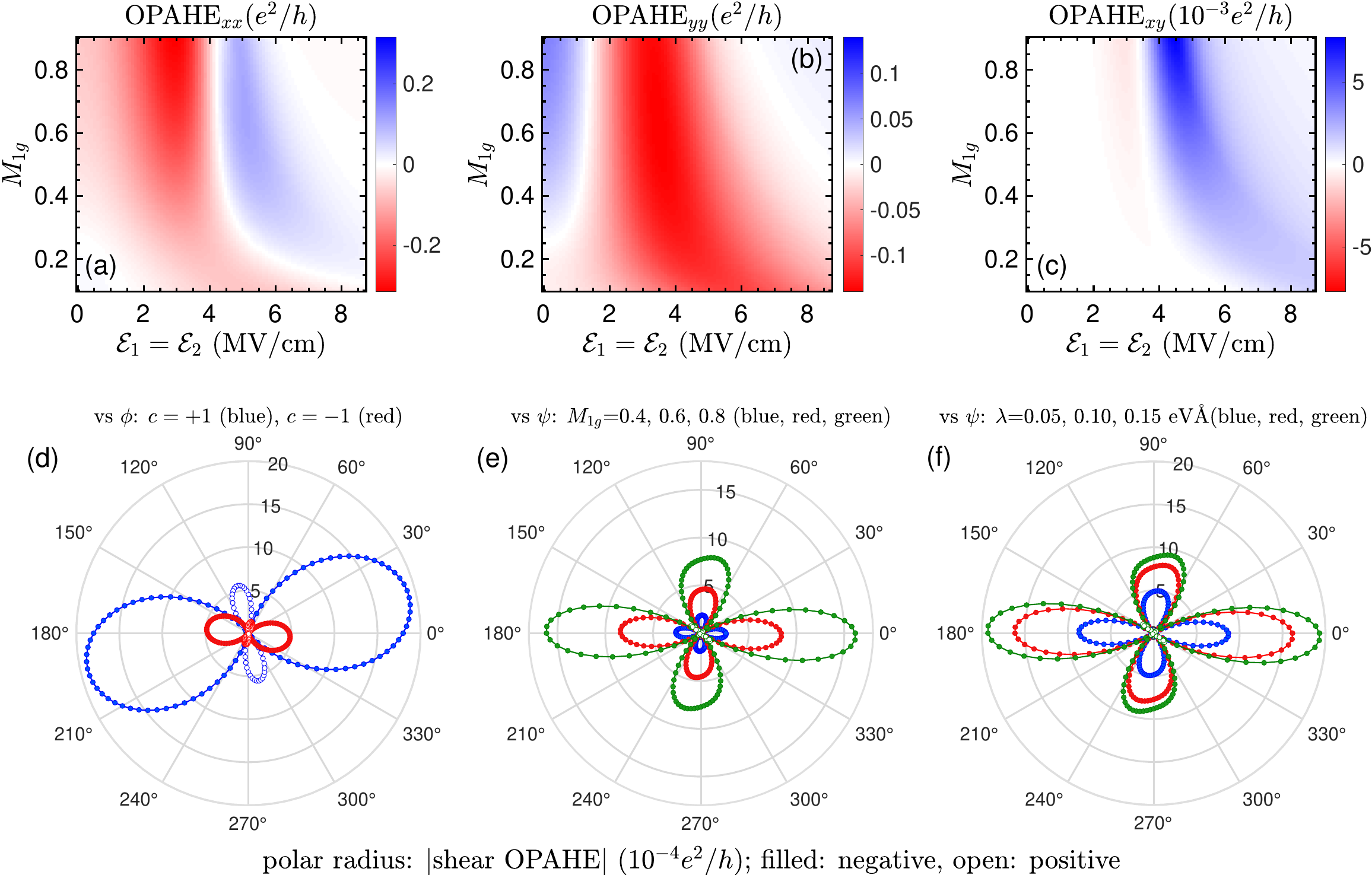}
			\caption{\textbf{Field, exchange and phase dependence of the OPAHE under the BCLPL drive.} (a--c) The $xx$ and $yy$ components (units of $e^2/h$) and the shear $xy$ component (units of $10^{-3}\,e^2/h$) versus the peak field $\mathcal{E}_1=\mathcal{E}_2$ and $M_{1g}$. (d--f) Polar plots of the shear OPAHE at the working point ($\mathcal{E}_1=3.3$~MV/cm, $\mathcal{E}_2=0.55\,\mathcal{E}_1$); the radius is $|\partial\sigma_{xy}/\partial u_{xy}|$ in $10^{-4}\,e^2/h$, and filled (open) symbols denote negative (positive) values. (d) Versus $\phi$ for $c=+1$ (blue) and $c=-1$ (red) at $\psi=\pi/3$. (e) Versus $\psi$ for $M_{1g}=0.4$, 0.6 and 0.8 (blue, red, green) at $\phi=\pi/3$. (f) Versus $\psi$ for $\lambda=0.05$, 0.10 and 0.15~eV\,\AA\ (blue, red, green) at $\phi=\pi/3$. The density is held at its undriven value at $\mu=E_F$ for each $M_{1g}$ and $\lambda$; other parameters as in Fig.~\ref{fig:scans}.}
			\label{fig:maps}
		\end{figure*}
		
		The lattice response is not the interference term. That term is proportional to the product of the two constant fields $\bar h_x\bar h_y\propto\mathcal{A}_1^4\mathcal{A}_2^2/\omega^2$ (next section) and therefore scales as $\alpha^6/\omega^2$, whereas the AM-specific lattice response, odd in $J_1$, is independent of frequency and scales as $\alpha^4$. The interference term is thus negligible at the lattice frequencies (Supplementary Notes~\ref{snote:sign} and \ref{snote:scans}). The lattice response also does not change with the optical phase $\phi$, and it survives when the circular beam is removed. It comes from the tilted linear second harmonic: a linear beam at angle $\psi$ breaks $M_x\mathcal{T}$ and $M_y\mathcal{T}$ on its own unless $\psi=0$ or $\pi/2$, and on the lattice, whose dispersion is not parabolic, the beam alone produces a shear OPAHE in the AM that vanishes at $\psi=0$, $\pi/4$ and $\pi/2$ and changes sign as $\sin4\psi$ (Supplementary Fig.~\ref{sfig:single}). In the AFM the same beam gives exactly zero at any frequency. A single linear beam satisfies $\mathbf{A}(T/2-t)=-\mathbf{A}(t)$, which together with time reversal forces $\Omega_n(-\mathbf{k})=-\Omega_n(\mathbf{k})$ on the Floquet bands of a time-reversal-symmetric system (Supplementary Note~\ref{snote:scans}). A single off-axis beam therefore separates the AM from the AFM on the lattice with an exact AFM null, and a two-sublattice N\'eel AFM gives the same results (Supplementary Note~\ref{snote:scans}). The two routes are complementary: the two-color response appears for any band and is phase-locked, the single-beam one needs a non-parabolic band and is about 100 times smaller at fixed density.
		
		Under the two-color drive the circular beam adds a helicity mass that does not depend on the exchange, so the AFM acquires a response that falls as $1/\omega$, and the AM response is the sum of this exchange-independent background and the AM-specific part. Their ratio follows $\hbar\omega/W$ (Supplementary Fig.~\ref{sfig:lattice} and Supplementary Note~\ref{snote:sign}), so under two colors the AM/AFM contrast is quantitative and needs $\hbar\omega$ above the bandwidth. All three lattice responses vanish at $\mathcal{A}_2=0$.
		
		Because the tilted linear beam makes the light-dressed bands shift linearly with shear strain, most of the lattice response at fixed Fermi level is a change in filling; at fixed density it is about two orders of magnitude smaller, while the magnitude of the AM/AFM ratio at $\hbar\omega=48t$ is again close to $1+\hbar\omega/W$ (Methods, Supplementary Note~\ref{snote:scans}). The lattice result therefore describes a film whose chemical potential is pinned, for example by its substrate, during the pulse. On the lattice the FM has a frequency-independent shear response that scales as $\alpha^2$; it is distinguished from the AM by its static Hall effect.\begin{figure*}[t]
			\centering
			\includegraphics[width=1\linewidth]{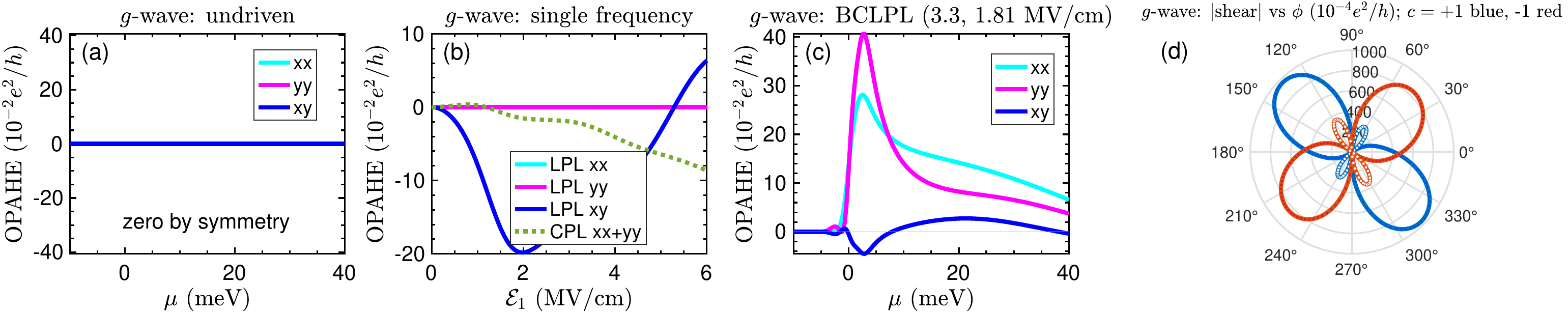}
			\caption{\color{black}\textbf{OPAHE of 2D $g$-wave Rashba AMs with out-of-plane N\'eel vector} (leading-order Floquet model, units of $e^2/h$ per unit strain). (a) Undriven, versus $\mu$: the $d$-wave AM has locked normal-strain components~[Fig.~\ref{fig:scans}(a)], while every component of the $g$-wave AM vanishes by symmetry ($C_{4v}$). (b) Single-frequency drive versus $\mathcal{E}_1$ at fixed density: components under LPL along $x$ and the trace under CPL ($c=+1$). (c) Components versus $\mu$ under BCLPL at $\mathcal{E}_1=3.3$~MV/cm, $\mathcal{E}_2=0.55\,\mathcal{E}_1$. (d) $|\partial\sigma_{xy}/\partial u_{xy}|$ (units of $10^{-4}\,e^2/h$) versus $\phi$ under the same BCLPL drive for $c=+1$ (blue) and $c=-1$ (red); filled (open) symbols denote negative (positive) values. Exchange $M_4k^4\sin4\theta\,e^{-k^2/\kappa^2}$ with $M_4=0.4$ and $\kappa=1.5k_F$ ($g$); other parameters as in Fig.~\ref{fig:scans}. The $g$-wave magnitudes depend on $\kappa$ and lie at strong drive; the selection rules do not depend on $\kappa$.}
			\label{fig:gi}
		\end{figure*}
		
		\subsection*{The shear OPAHE carries a phase-locked fingerprint}\label{sec:fingerprint}
		Figure~\ref{fig:maps}(a--c) maps the three components versus the field ($\mathcal{E}_1=\mathcal{E}_2$) and the exchange. Both normal-strain components change sign along curves in the $(\mathcal{E},M_{1g})$ plane [Fig.~\ref{fig:maps}(a,b)]. Below the validity bound $m_\xi=1$, at $\mathcal{E}\approx3.1$~MV/cm for $\mathcal{E}_1=\mathcal{E}_2$, the shear component is weakly negative and decreases as $M_{1g}$ is reduced [Fig.~\ref{fig:maps}(c)].
		
		The dependence on the optical phase follows from $H_{\rm eff}$. The shear OPAHE is odd under $M_x\mathcal{T}$ and $M_y\mathcal{T}$ separately, and at the working point these are broken only by the constant fields $\bar h_x$ and $\bar h_y$. To leading order it is therefore proportional to $\bar h_x\bar h_y$, with, for $M_{2g}=0$ [Eq.~\eqref{eq:hyb}, Methods],
		\begin{subequations}\label{eq_hxhy}
			\begin{align}
				\bar h_x\propto {} & M_{1g}\big(\cos\psi\sin\phi-2c\sin\psi\cos\phi\big)\,, \\
				\bar h_y\propto{} & M_{1g}\big(\sin\psi\sin\phi+2c\cos\psi\cos\phi\big)\,.
			\end{align}
		\end{subequations}Both fields flip sign under $\phi\to\phi+\pi$, so the response has period $\pi$ in $\phi$ and vanishes, changing sign, where $\tan\phi=2c\tan\psi$ ($\bar h_x=0$) or $\tan\phi=-2c\cot\psi$ ($\bar h_y=0$). The computed shear OPAHE follows this closely [Fig.~\ref{fig:maps}(d)]. Because it is proportional to $\bar h_x\bar h_y$, the shear OPAHE is of second order in $1/\omega$, whereas $H_{\rm eff}$ is truncated at first order; its phase dependence is fixed by symmetry, but its magnitude is not a controlled estimate.  In the exact continuum Floquet calculation the $\cos2\phi$ and $\sin2\phi$ components of the response agree with this leading-order result to within about 10\% at the working point. Beyond leading order a $\phi$-independent term is added, which reverses with $c$, vanishes for $\psi=0$ or $\pi/2$ and decays faster than $1/\omega^2$; at the working point it is comparable to the modulation, so the exact response keeps period $\pi$ but does not change sign. For $\psi=0$ the nodes are exact (Methods). Its ratio to $\bar h_x\bar h_y$ is nearly constant over the whole $\phi$ cycle, and the computed nodes sit where $\bar h_x\bar h_y$ vanishes; reversing the helicity moves the nodes as Eq.~\eqref{eq_hxhy} predicts and lowers the amplitude, because $c$ enters the momentum-linear terms and $h_z$ as well (Supplementary Note~\ref{snote:phase}). Versus $\psi$ the response keeps the same sign over most of the cycle, with lobes along the crystal axes and small opposite-sign lobes near $\psi\approx3\pi/4$ [Fig.~\ref{fig:maps}(e,f)], because $\psi$ also enters $h_z$ through the $\mathcal{A}_2^2M_{1g}\cos2\psi$ term. 
		
		Changing $M_{1g}$ and $\lambda$ rescales the lobes without moving them: the amplitude grows steeply with the exchange and saturates with the Rashba coupling. A signal that is absent at $\mathcal{A}_2=0$, is modulated with period $\pi$ in $\phi$ with the phase predicted by Eq.~\eqref{eq_hxhy}, and for an axis-aligned second harmonic changes sign at the predicted nodes, cannot be a static, thermal or strain-background artefact, which is what makes the fingerprint useful in an experiment.
		
		\subsection*{\texorpdfstring{Planar $g$-wave altermagnets need only one beam}{Planar g-wave altermagnets need only one beam}}\label{sec:gi}
		{\color{black}The selection rules change for higher even-parity altermagnets (Fig.~\ref{fig:gi} and Supplementary Note~\ref{snote:gi}). We take a planar $g$-wave exchange $M_4k^4\sin4\theta\,\sigma_z$, with the same out-of-plane N\'eel vector and Rashba coupling as before. The pristine magnet then keeps the unitary mirrors $M_x$ and $M_y$, and every OPAHE component vanishes, including the normal-strain pair that is locked but finite in the $d$-wave AM [Fig.~\ref{fig:gi}(a)]. Light acts already at zeroth order in $1/\omega$. The time average of $M_4f_4(\mathbf{k}+e\mathbf{A}/\hbar)$ under a linearly polarized beam contains a $d$-wave term $\propto M_4\xi^2k_F^2k^2\sin(2\theta+2\psi)$, whose axes are rotated by twice the polarization angle, and a uniform mass. A constant exchange is unchanged by this average, and the $d$-wave exchange gains only a uniform mass.
			
			Figure~\ref{fig:gi}(b) shows the consequence. For the $d$-wave AM a single beam polarized along $x$ unlocks the normal-strain pair but leaves the shear component zero~[Fig.~\ref{fig:scans}(b)], as do the AFM and FM. For the $g$-wave AM the same beam leaves the normal-strain components zero, because $M_x$ and $M_y$ survive, and turns on the shear component alone, while it leaves the Berry-curvature dipole zero (see below). It grows as $\mathcal{E}_1^2$ at weak field and becomes about two orders of magnitude larger than the $d$-wave value under the two-color drive.\begin{figure*}[t]
				\centering
				\includegraphics[width=0.7\linewidth]{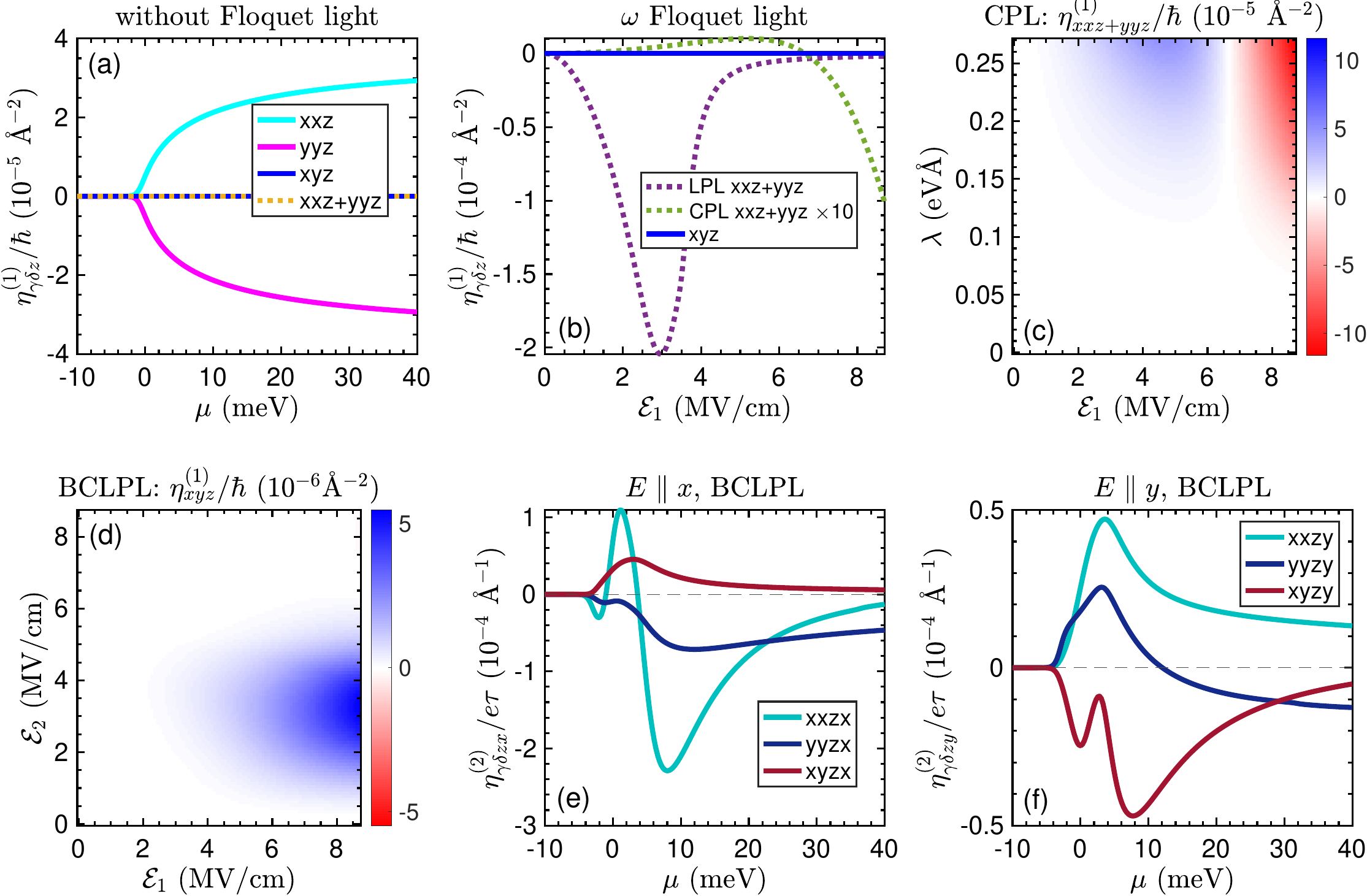}
				\caption{\textbf{Companion responses: linear EHV $\eta^{(1)}_{\gamma\delta z}$ (a--d) and nonlinear EHV $\eta^{(2)}_{\gamma\delta za}$ (e,f) of the driven Rashba AM.} (a) Undriven, versus $\mu$: locked longitudinal components and vanishing shear. (b) Longitudinal trace and shear versus $\mathcal{E}_1$ under single-frequency LPL and CPL ($c=+1$; $\times10$). (c) Longitudinal trace under CPL versus $\mathcal{E}_1$ and $\lambda$. (d) Shear EHV $\eta^{(1)}_{xyz}/\hbar$ (units of $10^{-6}\,\text{\AA}^{-2}$) under the two-frequency BCLPL drive versus $\mathcal{E}_1$ and $\mathcal{E}_2$; this panel is the leading-order model, and the exact calculation gives the opposite sign for $\xi\le1.5$ (Methods). (e,f) $\eta^{(2)}_{\gamma\delta za}/e\tau$ versus $\mu$ for a DC field along $x$ (e) and $y$ (f) under BCLPL at the working point ($\mathcal{E}_1=3.3$~MV/cm, $\mathcal{E}_2=0.55\,\mathcal{E}_1$). Parameters as in Fig.~\ref{fig:scans}; the density is held at its undriven value at $\mu=E_F$ in (b--d). Panels (b,c) for $\mathcal{E}_1\gtrsim6.2$~MV/cm and (d) for $\mathcal{E}_1+\mathcal{E}_2\gtrsim6.2$~MV/cm lie beyond $m_\xi=1$ (Methods); in particular the sign change of the CPL trace near $\mathcal{E}_1\approx6.7$~MV/cm in (c) is not reproduced by the exact continuum Floquet calculation (Methods).}
				\label{fig:ehv}
			\end{figure*}
			
			Circular light keeps $C_{4z}$ and gives only a trace. Under the BCLPL drive all components are finite [Fig.~\ref{fig:gi}(c)], and the shear OPAHE keeps period $\pi$ in $\phi$, with lobes whose orientation rotates by about $90^\circ$ when the helicity is reversed [Fig.~\ref{fig:gi}(d)]. A planar $g$-wave AM can therefore be told apart from an AFM with one linearly polarized beam, whereas in the parabolic model the $d$-wave AM needs the $\omega$--$2\omega$ interference; on the lattice a beam polarized away from the crystal axes suffices for the $d$-wave AM as well (see above). The $i$-wave AM ($M_6k^6\sin6\theta$) follows the same rule, with an induced $g$- and $d$-wave exchange (Supplementary Note~\ref{snote:gi} and Supplementary Fig.~\ref{sfig:iwave}). These results come from a continuum model with an exchange regularized at large $k$; the selection rules do not depend on the regularization, but the magnitudes do and they lie at strong drive.
			
			Planar $g$-wave AMs with this form have been predicted in Cairo-pentagonal monolayers such as FeS$_2$ and Nb$_2$FeB$_2$~\cite{Li2025}. The established $g$-wave AMs MnTe and CrSb are bulk-type: their spin splitting changes sign with $k_z$~\cite{Krempasky2024,Reimers2024,Yang2025CrSb}, so our 2D model does not describe them directly.}
		
		\subsection*{Companion responses: shear and nonlinear Hall viscosity}\label{sec:ehv}
		The OPAHE has two companions that are activated by the same symmetry breaking. Evaluating the adiabatic response of the kinematic stress $T_{\alpha\beta}=k_\alpha v_\beta$ to a time-dependent strain gives the geometric (Berry-curvature) part of the linear EHV,\begin{equation}\label{eq_3}
			\eta^{(1)}_{\gamma\delta z}=-\hbar\sum_n\int\frac{d^2\mathbf{k}}{(2\pi)^2}\,k_\gamma k_\delta\,\Omega^n_z(\mathbf{k})\,f(\varepsilon_n)\,,
		\end{equation}which is the intrinsic geometric contribution only; the full Hall viscosity of a crystal contains further terms~\cite{RaoBradlyn2020,PhysRevB.86.245309} that we do not evaluate. A DC field along $a\in\{x,y\}$ shifts the distribution within the relaxation-time approximation~\cite{RevModPhys.87.1213,RevModPhys.82.1959} and gives the nonlinear EHV,\begin{subequations}\label{eq_4}
			\begin{align}
				\eta^{(2)}_{\gamma\delta za}&=e\tau\hbar\sum_n\int\frac{d^2\mathbf{k}}{(2\pi)^2}\,k_\gamma k_\delta\,v^n_a\,\Omega^n_z\,\delta\big(E_F-\varepsilon_n\big)\label{eq_4a}\\
				&=e\tau\sum_n\int\frac{d^2\mathbf{k}}{(2\pi)^2}\,f^n_0\,\partial_{k_a}\!\big(k_\gamma k_\delta\,\Omega^n_z\big)\,,\label{eq_4b}
			\end{align}
		\end{subequations}the rank-2 stress analogue of the Berry-curvature dipole~\cite{PhysRevLett.115.216806}, with transport time $\tau$ (Methods). Equations~\eqref{eq_5} and \eqref{eq_4a} are two velocity moments of the same Fermi-contour density, $\Omega_z\delta(E_F-\varepsilon)$: the OPAHE weights it by the $C_{2z}$-even moment $k_\gamma v_\delta$, and $\eta^{(2)}$ by the $C_{2z}$-odd moment $k_\gamma k_\delta v_a$. The OPAHE therefore survives in the pristine AM, whereas $\eta^{(2)}$ additionally requires $C_{2z}$ breaking. They are related, not equivalent.\begin{table*}[t]
			\centering
			\caption{\textbf{Selection rules for the OPAHE and the linear and nonlinear EHV of a 2D Rashba magnet} \textbf{with out-of-plane N\'eel vector (FM: magnetization).} FM: constant exchange; AFM: collinear, opposite-spin sublattices related by translation or inversion, no exchange splitting; both behave alike under any drive. L, T: longitudinal ($xx,yy$) and shear ($xy$) components. Trace: $xx=yy$; Locked: $xx=-yy$; Unlocked: neither. $\mathcal{S}=\{M_x\mathcal{T},M_y\mathcal{T},C_{2z}\}$. BCD: Berry-curvature dipole of the nonlinear Hall effect, Eq.~\eqref{eq:bcd}. $\omega$: circularly polarized light, or linearly polarized light along a crystal axis. The \xmark\ entries hold in the parabolic continuum model at $\mathcal{O}(\omega^{-1})$. On the lattice, under the two-color drive, the AFM shear OPAHE is finite but smaller than the AM one by about $\hbar\omega/W$ and the FM shear OPAHE is finite, whereas a single linear beam away from the crystal axes gives a finite AM shear OPAHE and an exactly vanishing AFM one (Fig.~\ref{fig:scans}(g), Supplementary Fig.~\ref{sfig:lattice}, Supplementary Note~\ref{snote:scans}).}\label{tab1}
			\vspace{0.3em}
			{\footnotesize\setlength{\tabcolsep}{15.4pt}\renewcommand{\arraystretch}{1.6}\renewcommand{\cmark}{\textcolor{green!60!black}{\ding{52}}}\renewcommand{\xmark}{\textcolor{red}{\ding{56}}}
				\begin{tabular}{cc|cc|ccc}
					\hline\hline
					& & \multicolumn{2}{c|}{\textbf{Other magnets, any drive}} & \multicolumn{3}{c}{\textbf{AM}} \\
					& \textbf{Comp.} & \textbf{FM} & \textbf{AFM} & \textbf{Pristine} & \textbf{$\omega$} & \textbf{$\omega$--$2\omega$} \\
					\hline
					\multirow{2}{*}{\textbf{OPAHE}}
					& \textbf{L} & \cmark\, Trace & \cmark\, Trace & \cmark\, Locked & \cmark\, Unlocked & \cmark\, Unlocked \\
					& \textbf{T} & \xmark & \xmark & \xmark & \xmark & \cmark \\
					\hline
					\multirow{2}{*}{\textbf{\shortstack{Linear\\EHV}}}
					& \textbf{L} & \cmark\, Trace & \cmark\, Trace & \cmark\, Locked & \cmark\, Unlocked & \cmark\, Unlocked \\
					& \textbf{T} & \xmark & \xmark & \xmark & \xmark & \cmark \\
					\hline
					\textbf{Nonlin. EHV} & \textbf{L, T} & \xmark & \xmark & \xmark & \xmark & \cmark \\
					\hline
					\textbf{BCD} & $D_x,D_y$ & \xmark & \xmark & \xmark & \xmark & \cmark \\
					\hline
					\multicolumn{2}{c|}{\textbf{Symmetries kept}} & $\mathcal{S}$ & $\mathcal{S}$ & $\mathcal{S}$, $C_{4z}\mathcal{T}$ & $\mathcal{S}$ & none \\
					\hline\hline
			\end{tabular}}
		\end{table*}
		
		Figure~\ref{fig:ehv} shows the same sequence as Fig.~\ref{fig:scans}. In the undriven AM the longitudinal EHV is locked, $\eta^{(1)}_{xxz}/\hbar=-\eta^{(1)}_{yyz}/\hbar$, and the shear EHV vanishes [Fig.~\ref{fig:ehv}(a)]. A single-frequency drive lifts the lock and produces a nonzero longitudinal trace [Fig.~\ref{fig:ehv}(b,c)]. Under LPL the trace has a dip at $\mathcal{E}_1\approx3$~MV/cm, where the upper band edge approaches the Fermi level, as for the OPAHE. Under CPL it grows with both $\lambda$ and $\mathcal{E}_1$, because at $\mathcal{A}_2=0$ the corrections to $h_{x,y}$ scale as $\lambda\mathcal{A}_1^2$. The shear stays zero because $M_{x,y}\mathcal{T}$ survive.
		
		Only the two-frequency drive produces a finite shear EHV, which vanishes if either beam is removed and remains a small fraction of the longitudinal value [Fig.~\ref{fig:ehv}(d)]; its sign and size are model dependent, since the exact continuum calculation gives the opposite sign at and below the working point (Methods). The nonlinear EHV is zero in equilibrium and under single-frequency light, since $C_{2z}$ makes the integrand of Eq.~\eqref{eq_4a} odd. The constant in-plane fields break $C_{2z}$ and produce a finite signal concentrated near the band bottom [Fig.~\ref{fig:ehv}(e,f)], such that rotating the DC bias selects different tensor channels.
		
		\subsection*{\texorpdfstring{Comparison with the nonlinear Hall effect}{Comparison with the nonlinear Hall effect}}\label{sec:nlh}
		{\color{black}A second-order Hall current, $j_a\propto(e^3\tau/\hbar^2)\,D_bE_cE_d$, is a natural alternative probe. It is set by the Berry-curvature dipole~\cite{PhysRevLett.115.216806}\begin{align}\label{eq:bcd}
				D_a={}&\sum_n\int\frac{d^2\mathbf{k}}{(2\pi)^2}\,f^n_0\,\partial_{k_a}\Omega^n_z\notag \\={}&\hbar\sum_n\int\frac{d^2\mathbf{k}}{(2\pi)^2}\,v^n_a\,\Omega^n_z\,\delta\big(E_F-\varepsilon_n\big)\,,
			\end{align}
			which is dimensionless in 2D and is the third velocity moment of the same Fermi-contour density as Eqs.~\eqref{eq_5} and \eqref{eq_4a}. $D_a$ is odd under $C_{2z}$, so in the $d$-wave AM it vanishes in equilibrium and under single-frequency light, and at leading order in $1/\omega$ it vanishes in the AFM and FM, exactly like the shear OPAHE. Under the BCLPL drive it becomes finite and, like the shear OPAHE, is largest near the band bottom (Supplementary Note~\ref{snote:bcd}). For the $d$-wave AM the two probes therefore answer the same symmetry question.
			
			They differ in four respects. (i) In the planar $g$-wave AM a single linearly polarized beam keeps $C_{2z}$, so $D_a$ stays zero while the shear OPAHE is large; only the OPAHE gives a one-beam test there. (ii) $D_a$ is odd in the constant in-plane fields and changes sign under $\phi\to\phi+\pi$, whereas the shear OPAHE is even and has period $\pi$; the two phase fingerprints are complementary, and measuring both is a consistency check. By the same reasoning as for Eq.~\eqref{eq_hxhy}, $D_x$ is odd under $M_y\mathcal{T}$ only and $D_y$ under $M_x\mathcal{T}$ only, so at leading order $D_x\propto\bar h_y$ and $D_y\propto\bar h_x$, and the nodes of the shear OPAHE in $\phi$ are the union of those of $D_x$ and $D_y$ (Supplementary Note~\ref{snote:bcd}). (iii) The OPAHE is a linear Hall response read out at the strain-modulation frequency, whereas the nonlinear Hall signal is quadratic in the current and appears at the second harmonic, where Joule heating, thermoelectric and capacitive contributions are largest, especially under optical pumping. (iv) Circular light alone gives any magnet, the AFM included, a helicity mass and an ordinary light-induced Hall signal; the strain lock-in removes it from the OPAHE channel by construction. 
            
            The price is that the OPAHE needs a modulated shear strain in addition to the pump, which is experimentally harder than passing a current, and the $\hbar\omega/W$ contrast beyond leading order has been established on the lattice only for the OPAHE.}
		
		\subsection*{Summary of the selection rules}\label{sec:summary}
		Table~\ref{tab1} collects the results of the preceding sections. For the OPAHE, the linear and nonlinear EHV and the Berry-curvature dipole, it lists whether each component is finite without light, under circular or axial linear light and under the $\omega$--$2\omega$ drive, together with the symmetries that survive. Two features stand out. First, among these drives only the bichromatic one breaks $M_x\mathcal{T}$, $M_y\mathcal{T}$ and $C_{2z}$ together and switches on every response of the $d$-wave AM, whereas circular or axial linear light unlocks only the longitudinal pair. Second, in the parabolic continuum model at leading order in $1/\omega$ all drive-induced responses vanish in the AFM and FM references, so a finite shear OPAHE is specific to altermagnetic order.

        These rules follow from symmetry alone and carry over to other magnetic point groups. Because $\sigma_{xy}$ transforms like $M_z$ and strain is even under time reversal, the OPAHE tensor has the symmetry of the piezomagnetic tensor. Its allowed components are those of the intersection of the magnetic point group of the crystal ($4'm'm$ for our $d$-wave AM, $4mm$ and $6mm$ for the planar $g$- and $i$-wave AMs) with the symmetry group of the drive, including its dynamical symmetries (Supplementary Note~\ref{snote:sym}). Two consequences hold for any point group. A drive that is invariant under time reversal combined with a half-period shift, such as one linearly polarized beam, leaves the OPAHE of a compensated collinear AFM exactly zero, whereas an AM responds whenever the reduced group allows the component. A drive that breaks time reversal makes the AFM response symmetry allowed, and the AM/AFM distinction then rests on its size.
		
		\section*{Discussion}\label{sec:discussion}
		We have introduced the OPAHE and shown that phase-locked bichromatic driving turns the Hall response of a Rashba AM from symmetry-locked into a tensor with shear and nonlinear components that are exactly zero without the second harmonic, and that vanish for AFMs and FMs in the continuum model at leading order in $1/\omega$. The shear OPAHE follows the product of the two drive-induced in-plane fields, so its nodes in the optical phase are fixed by the polarization of the beams. 
		
		On the lattice a single off-axis linear beam is a second route with an exact AFM null, and the two-color AFM response is smaller by about $\hbar\omega/W$; the two-color route is generic and phase-locked, the single-beam one depends on band shape and filling. The test is differential: the pump can be switched, the second harmonic removed, and the phase $\phi$ rotated, each of which must change the signal in the way the symmetry analysis dictates. 
		
		The shear OPAHE is the most accessible observable. A dynamic piezoelectric strain $u_{xy}(t)$ applied to an altermagnetic film with interfacial Rashba coupling during bichromatic pumping produces $\Delta V_H\propto(\partial\sigma_{xy}/\partial u_{xy})\,u_{xy}(t)$ (Fig.~\ref{fig:schematic}), and a lock-in amplifier isolates the strain-locked part from static backgrounds~\cite{PhysRevB.111.184408,PhysRevB.88.085113}, including the light-induced Hall signal, which does not depend on strain. Pure shear needs opposite-sign strains along the two diagonals, and rotating the sample by $45^\circ$ provides a check. For the two-color $d$-wave test the natural targets are single layers or ultrathin films of the layered metallic AMs KV$_2$Se$_2$O~\cite{Jiang2025} and Rb$_{1-\delta}$V$_2$Te$_2$O~\cite{Zhang2025RbVTeO}, whose V$_2X_2$O layers are planar $d$-wave AMs; in KV$_2$Se$_2$O the N\'eel vector points out of the plane, as in our model~\cite{Jiang2025}. These materials realize the symmetry of the model but have wide bands, so for a mid-infrared pump $\hbar\omega<W$ and the two-color AM/AFM contrast beyond leading order is of order one (see below). For them the single-beam route is the natural test: a linear beam polarized away from the crystal axes gives a shear OPAHE in the AM, while the AFM response vanishes exactly at any frequency, with no condition on the bandwidth. The two-color contrast criterion $\hbar\omega\gg W$ calls instead for a narrow-band realization, for which we know no established planar $d$-wave AM.
		
		Our analysis applies to an individual layer, so in multilayer films the interlayer stacking of the magnetic order must preserve the planar $d$-wave order. The Rashba coupling can come from a substrate, a capping layer or a gate. For the single-beam $g$-wave test the candidates are the predicted Cairo-pentagonal monolayers~\cite{Li2025}.
		
		A collinear AFM film with the same Rashba coupling is the control. For $\hbar\omega=0.3$~eV and $k_F\approx0.07\,\text{\AA}^{-1}$, peak fields $\mathcal{E}_1\approx2$--3~MV/cm give $\xi\approx1$--1.5 and require a mid-infrared parametric amplifier with a $\beta$-BaB$_2$O$_4$ crystal for the second harmonic~\cite{Shan2021}.
		
		The signal is small. At the working point the shear OPAHE is of order $10^{-4}\,e^2/h$ per unit strain, also when strain enters through deformation potentials of order one (Methods), and the exact continuum calculation gives up to $10^{-3}\,e^2/h$. A strain of $10^{-3}$ therefore changes the Hall conductance by $10^{-7}$--$10^{-6}\,e^2/h$; for a film with a sheet resistance of $1~\mathrm{k}\Omega$ and a current of 1~mA this is a Hall voltage of a few to a few tens of nanovolts. The signal exists only during the pump pulse, so with picosecond pulses at kilohertz to hundred-kilohertz repetition rates the duty cycle is $10^{-9}$--$10^{-7}$, and a time-averaged lock-in cannot detect it. Time-resolved on-chip detection, as used for the light-induced anomalous Hall effect in graphene~\cite{McIver2020}, is required, and the OPAHE is still orders of magnitude below the Hall signals resolved there. Heating is the second constraint: the working point corresponds to a peak intensity of order $30~\mathrm{GW/cm^2}$, and absorption of a few percent in a 10-nm film raises the temperature by of order $10^2$~K, which can exceed the N\'eel temperature. Our results also assume a prethermal occupation, a Fermi function on the Floquet bands at fixed density, which requires the pulse to be longer than the electronic thermalization time and shorter than the heating time. The OPAHE is therefore primarily a symmetry diagnostic; a measurement favors low fields, short pulses, large static strain differences and a density near the band bottom. The exact continuum calculation gives the same sign and a value several times larger (Methods), so the leading-order value is not a controlled estimate of the size.
		
		Continuum magnitudes are leading-order estimates ($m_\xi\approx0.75$ at the working point), and a two-color lattice contrast of order 10 at $\hbar\omega=0.3$~eV needs a bandwidth of order 30~meV (Supplementary Fig.~\ref{sfig:regime}); the single-beam AFM null does not depend on $W$.
		
		\section*{Methods}\label{methods}
		\subsection*{High-frequency Floquet expansion}\label{sec:magnus}
		With $\mathbf{k}\to\mathbf{k}+\tilde{\mathbf{A}}(t)$, $\tilde{\mathbf{A}}=e\mathbf{A}/\hbar$, the Hamiltonian is $\mathcal{H}(t)=\sum_ih_i(t)\sigma_i$ with\begin{subequations}\label{eq:Ht}
			\begin{align}
				h_0(t)={}&\frac{\hbar^2}{2m_e}\big[(k_x+\tilde A_x)^2+(k_y+\tilde A_y)^2\big]\,,\\
				h_x(t)={}&-\lambda(k_y+\tilde A_y)\,,\quad h_y(t)=\lambda(k_x+\tilde A_x)\,,\\
				h_z(t)={}&\frac{\hbar^2}{2m_e}\big[M_{1g}\big((k_x+\tilde A_x)^2-(k_y+\tilde A_y)^2\big)\notag \\ {} &+2M_{2g}(k_x+\tilde A_x)(k_y+\tilde A_y)\big]\,.
			\end{align}
		\end{subequations}To $\mathcal{O}(\omega^{-1})$, $\mathcal{H}_{\rm eff}\approx\mathcal{H}^{(0)}+\sum_{n>0}[\mathcal{H}^{(n)},\mathcal{H}^{(-n)}]/(n\hbar\omega)$ with Fourier components $\mathcal{H}^{(n)}$. Using $[\mathbf{a}\cdot\boldsymbol{\sigma},\mathbf{b}\cdot\boldsymbol{\sigma}]=2i(\mathbf{a}\times\mathbf{b})\cdot\boldsymbol{\sigma}$ and $\mathbf{h}^{(-n)}=(\mathbf{h}^{(n)})^*$, the dynamical corrections to the in-plane fields are\begin{subequations}\begin{align}
				\Delta h_x={}&\sum_{n>0}\frac{-4}{n\hbar\omega}\,\text{Im}\big[h_y^{(n)}(h_z^{(n)})^*\big]\,,\\	\Delta h_y={}&\sum_{n>0}\frac{+4}{n\hbar\omega}\,\text{Im}\big[h_x^{(n)}(h_z^{(n)})^*\big]\,.\label{eq:delta_hy}
		\end{align}\end{subequations}
		For the bilinearly polarized $\omega$--$2\omega$ drive,{\small\begin{subequations}\label{eq:eff_blpl}
				\begin{align}
					h_0^{\rm lin}&=\frac{\hbar^2}{2m_e}(k_x^2+k_y^2)+\frac{e^2(\mathcal{A}_1^2+\mathcal{A}_2^2)}{4m_e}\,,\\
					h_x^{\rm lin}&=-\lambda k_y+\frac{e^3\lambda\mathcal{A}_1^2\mathcal{A}_2\sin\phi}{8\hbar^2m_e\omega}\big(3M_{1g}\cos\psi+4M_{2g}\sin\psi\big)\,,\\
					h_y^{\rm lin}&=\lambda k_x-\frac{e^3\lambda\mathcal{A}_1^2\mathcal{A}_2\sin\phi}{8\hbar^2m_e\omega}M_{1g}\sin\psi\,,\\
					h_z^{\rm lin}&=M^d_{\mathbf{k}}+\frac{e^2}{4m_e}\Big[\mathcal{A}_1^2M_{1g}+\mathcal{A}_2^2\big(M_{1g}\cos2\psi+M_{2g}\sin2\psi\big)\Big]\,.
				\end{align}
		\end{subequations}}At $\mathcal{A}_2=0$ this is the single-frequency LPL drive of Figs.~\ref{fig:scans}(b) and \ref{fig:ehv}(b). The $\mathcal{A}_1^2\mathcal{A}_2$ terms are of the same order in $1/\omega$ as the $\mathcal{A}_1^2$ terms. 
		
		For bicircularly polarized light, $\mathbf{A}(t)=\mathcal{A}_1(\cos\omega t\,\hat x+c\sin\omega t\,\hat y)+\mathcal{A}_2[\cos(2\omega t+\phi)\,\hat x+c'\sin(2\omega t+\phi)\,\hat y]$ with $c'=-c$ ($c'=c$) for counter-rotating (co-rotating) beams,\begin{subequations}\label{eq:bcpl}
			\begin{align}
				h_0^{\rm cir}={}&\frac{\hbar^2}{2m_e}(k_x^2+k_y^2)+\frac{e^2(\mathcal{A}_1^2+\mathcal{A}_2^2)}{2m_e}\,,\\
				h_x^{\rm cir}={}&-\lambda k_y+\frac{e^2\lambda\Sigma_c}{\hbar m_e\omega}\big(M_{1g}k_y-M_{2g}k_x\big)\notag\\
				&+\zeta_x\Lambda\big(M_{1g}\sin\phi+cM_{2g}\cos\phi\big)\,,\\
				h_y^{\rm cir}={}&\lambda k_x+\frac{e^2\lambda\Sigma_c}{\hbar m_e\omega}\big(M_{1g}k_x+M_{2g}k_y\big)\notag\\
				&+\zeta_y\Lambda\big(cM_{1g}\cos\phi-M_{2g}\sin\phi\big)\,,\\
				h_z^{\rm cir}={}&M^d_{\mathbf{k}}-\frac{e^2\lambda^2}{\hbar^3\omega}\Sigma_c\,,
			\end{align}
		\end{subequations}where $\Sigma_c=c\mathcal{A}_1^2+c'\mathcal{A}_2^2/2$, $\Lambda=e^3\lambda\mathcal{A}_1^2\mathcal{A}_2/(2\hbar^2m_e\omega)$, $\zeta_x=\zeta_y=3/2$ for counter-rotating and $\zeta_x=-1/2$, $\zeta_y=1/2$ for co-rotating beams (Supplementary Note~\ref{snote:bcpl}).
		
		We use BCLPL rather than BLPL or BCPL for two reasons. A circular fundamental is a weak perturbation: it adds a mass of order $\lambda^2\mathcal{A}_1^2/\omega$, whereas a linear fundamental adds the exchange mass $e^2\mathcal{A}_1^2M_{1g}/4m_e$, which is comparable to $E_F$ at the working point and reshapes the Fermi surface. In addition, the polarization angle $\psi$ of the linear second harmonic, absent in BCPL, sets together with $\phi$ and $c$ the orientation of the in-plane field and the sign of the response. At the working point the peak field of the second harmonic is $1.1\,\mathcal{E}_1$, so the two beams have comparable intensity and the fundamental must be attenuated after doubling, or the two colors generated separately.
		
		For the hybrid drive of Eq.~\eqref{eq_A} (circular fundamental, linear second harmonic),
		\begin{subequations}\label{eq:hyb}
			\begin{align}
				h_0^{\rm hyb}={}&\frac{\hbar^2}{2m_e}(k_x^2+k_y^2)+\frac{e^2(2\mathcal{A}_1^2+\mathcal{A}_2^2)}{4m_e}\,,\\[2pt]
				h_x^{\rm hyb}={}&-\lambda k_y+\frac{e^2\lambda\mathcal{A}_1^2}{4\hbar^2m_e\omega}\Big[4c\hbar(M_{1g}k_y-M_{2g}k_x)\notag\\
				&+\mathcal{A}_2e\big(M_{1g}\cos\psi\sin\phi+2M_{2g}\sin\psi\sin\phi\notag\\
				&+c(M_{2g}\cos\psi\cos\phi-2M_{1g}\sin\psi\cos\phi)\big)\Big]\,,\\[2pt]
				h_y^{\rm hyb}={}&\lambda k_x+\frac{e^2\lambda\mathcal{A}_1^2}{4\hbar^2m_e\omega}\Big[4c\hbar(M_{1g}k_x+M_{2g}k_y)\notag\\
				&+\mathcal{A}_2e\big(-2M_{2g}\cos\psi\sin\phi+M_{1g}\sin\psi\sin\phi\notag\\
				&+c(2M_{1g}\cos\psi\cos\phi+M_{2g}\sin\psi\cos\phi)\big)\Big]\,,\\[2pt]
				h_z^{\rm hyb}={}&M^d_{\mathbf{k}}+\frac{e^2}{4m_e}\Big[-\frac{4c\lambda^2m_e}{\hbar^3\omega}\mathcal{A}_1^2\notag\\
				&+\mathcal{A}_2^2\big(M_{1g}\cos2\psi+M_{2g}\sin2\psi\big)\Big]\,.
			\end{align}
		\end{subequations}
		The $\mathbf{k}$-independent parts of $h_x^{\rm hyb}$ and $h_y^{\rm hyb}$ are the constant fields $\bar h_x$ and $\bar h_y$ of Eq.~\eqref{eq_hxhy}.

		\subsection*{Ferromagnet and antiferromagnet}\label{sec:fmafm}
		Replacing $M^d_{\mathbf{k}}$ by a constant $M_0$ (FM, magnetization out of plane) or by zero (AFM with spin-degenerate bands) removes all harmonics of $h_z$, so $\Delta h_{x,y}$ of Eq.~\eqref{eq:delta_hy} vanish. The hybrid Hamiltonian reduces to $h_x=-\lambda k_y$, $h_y=\lambda k_x$, $h_z=M_0-c\,e^2\lambda^2\mathcal{A}_1^2/\hbar^3\omega$, which keeps $M_x\mathcal{T}$, $M_y\mathcal{T}$ and $C_{2z}$ for any $\mathcal{A}_{1,2}$, $\phi$, $\psi$. Hence $\eta^{(1)}_{xyz}$, $\eta^{(2)}$ and the shear OPAHE vanish, which we confirm numerically [Fig.~\ref{fig:scans}(f)].
		
		\subsection*{Derivation of the Hall viscosity and of OPAHE}\label{sec:deriv}
		Under a uniform strain $u_{\alpha\beta}$, $k_\alpha\to k_\alpha-u_{\alpha\beta}k_\beta$, so $T_{\alpha\beta}=-\partial\mathcal{H}/\partial u_{\alpha\beta}=k_\alpha v_\beta$ and $\partial_{u_{\alpha\beta}}=-k_\alpha\partial_{k_\beta}$, with strain-space Berry connection $\mathcal{R}^{(u)}_{\alpha\beta}=-k_\alpha\mathcal{R}^{(k)}_\beta$. The curvature is
		\begin{equation}
			\Omega^{(u)}_{(\gamma\delta)(\alpha\beta)}=\partial_{u_{\gamma\delta}}\big(-k_\alpha\mathcal{R}^{(k)}_\beta\big)-\partial_{u_{\alpha\beta}}\big(-k_\gamma\mathcal{R}^{(k)}_\delta\big)\,.
		\end{equation}
		Expanding gives $k_\gamma k_\alpha\Omega^{(k)}_{\delta\beta}+\big(k_\gamma\delta_{\alpha\delta}\mathcal{R}^{(k)}_\beta-k_\alpha\delta_{\gamma\beta}\mathcal{R}^{(k)}_\delta\big)$. The bracket contains the bare Berry connection and is not gauge invariant; the complete Hall viscosity has further contributions~\cite{RaoBradlyn2020,PhysRevB.86.245309} that we do not evaluate, and we keep only $k_\gamma k_\alpha\Omega^{(k)}_{\delta\beta}$. Summing over occupied states and contracting with $\eta_{\gamma\delta\lambda}\equiv\epsilon_{\lambda\alpha\beta}\eta_{\gamma\delta\alpha\beta}$ yields Eq.~\eqref{eq_3}.
		
		In the relaxation-time approximation a DC field shifts the distribution by $f^n_1=\frac{e\tau}{\hbar}E_a\partial_{k_a}f^n_0$. Replacing $f$ by $f_1$ in Eq.~\eqref{eq_3} gives $\eta^{(2)}_{\gamma\delta za}=-e\tau\sum_n\int\frac{d^2\mathbf{k}}{(2\pi)^2}\,k_\gamma k_\delta\,\Omega^n_z\,\partial_{k_a}f^n_0$. At zero temperature $\partial_{k_a}f^n_0=-\hbar v^n_a\,\delta(E_F-\varepsilon_n)$, which yields Eq.~\eqref{eq_4a}. Integrating by parts gives Eq.~\eqref{eq_4b}, whose integrand $f^n_0[\delta_{a\gamma}k_\delta\Omega^n_z+\delta_{a\delta}k_\gamma\Omega^n_z+k_\gamma k_\delta\,\partial_{k_a}\Omega^n_z]$ keeps all three terms.
		
		For the OPAHE, the strain operator is applied to the Berry curvature at fixed band occupation; integrating by parts (closed Fermi pockets),
		\begin{equation}
			\frac{\partial\sigma_{xy}}{\partial u_{\gamma\delta}}=\frac{e^2}{\hbar}\int\frac{d^2\mathbf{k}}{(2\pi)^2}\,\Omega_z\,\frac{\partial}{\partial k_\delta}\big(k_\gamma f_0\big)\,.
		\end{equation}
		Expanding gives $\delta_{\gamma\delta}f_0+k_\gamma\partial_{k_\delta}f_0$: the first term is the volumetric contribution $\delta_{\gamma\delta}\sigma_{xy}$, present only for normal strain, and the second is the Fermi-contour term of Eq.~\eqref{eq_5} at zero temperature. For symmetric shear strain $u_{xy}=u_{yx}$ the $(xy)$ and $(yx)$ terms add, giving the kernel $k_yv_x+k_xv_y$; the lattice calculation, in which $u_{xy}$ enters both off-diagonal entries of $u$, uses the same definition. This rigid-band prescription fixes the symmetry of the response, and hence the selection rules, but not its magnitude uniquely: applying the operator to the occupation instead reverses the sign of the Fermi-contour term, and applying it to both leaves only the volumetric term. 
		
		To estimate the size with strain entering the Hamiltonian, we write the kinetic term as $\frac{\hbar^2}{2m_e}\mathbf{q}^{\rm T}(1-2g_tu)\mathbf{q}$ and the Rashba term with $(1-g_\lambda u)\mathbf{q}$, where $\mathbf{q}=\mathbf{k}+e\mathbf{A}/\hbar$, $u=u_{xy}$, and $g_t$, $g_\lambda$ are dimensionless deformation potentials ($g=1$ is a purely geometric deformation); a shear strain changes the $d_{x^2-y^2}$ exchange only at second order. At the working point and fixed density the shear OPAHE is then $(2.8\,g_t-2.4\,g_\lambda)\times10^{-4}\,e^2/h$ per unit strain. It obeys the same selection rules and has the same nodes in $\phi$ as Eq.~\eqref{eq_5}, and for $g$ of order 1--3 it is of the same order as the result of Eq.~\eqref{eq_5}. At fixed Fermi level the kinetic channel is instead dominated by a light-induced band shift, as on the lattice. The lattice calculation couples strain through the bond vectors and need not agree with Eq.~\eqref{eq_5} in magnitude.
		
		\subsection*{Parameters, numerics and validity of the expansion}\label{sec:params}
		We use the free-electron mass $m_e$, $\hbar\omega=0.3$~eV, $M_{1g}=0.8$, $M_{2g}=0$, $\lambda=0.1$~eV\,\AA, $c=+1$ and $\phi=\psi=\pi/3$ unless stated otherwise. $E_F=\hbar^2k_F^2/2m_e=20$~meV defines $k_F=0.0725\,\text{\AA}^{-1}$ ($\hbar\omega/E_F=15$, $\lambda k_F/E_F=0.36$; with $M_{1g}=0.8$ the lower band is nearly flat along one axis and the spin splitting on the Fermi contour reaches about 160~meV, roughly half of $\hbar\omega$, so the separation of scales is closer to a factor of 2), and $\xi_i=1$ corresponds to $\mathcal{E}_i=2.2$~MV/cm. In Figs.~\ref{fig:scans}(b--d), \ref{fig:maps} and \ref{fig:ehv}(b--d) the density is held at its undriven value at $\mu=E_F$ (for each $M_{1g}$ and $\lambda$ in Fig.~\ref{fig:maps}); the $\mu$ scans of Figs.~\ref{fig:scans}(a,e,f) and \ref{fig:ehv}(a,e,f) are at fixed drive. Strain derivatives are taken at fixed Fermi level, which represents a film whose chemical potential is pinned by its substrate during the pulse, whereas the field scans hold the density at its undriven value.
		
		The two bands $\varepsilon_\pm=h_0\pm|\mathbf{h}|$ of $H_{\rm eff}$ have Berry curvature $\Omega^\pm_z=\mp\,\mathbf{h}\cdot(\partial_{k_x}\mathbf{h}\times\partial_{k_y}\mathbf{h})/2|\mathbf{h}|^3$, evaluated by finite differences on a uniform square $\mathbf{k}$ grid covering $|k_{x,y}|\le3k_F$ ($5k_F$ for the undriven $\mu$ scans and $4.5k_F$ for the maps of Fig.~\ref{fig:maps}), with $\delta(E_F-\varepsilon)$ replaced by $-\partial f/\partial\varepsilon$ at $k_BT=0.02E_F$. At fixed density the chemical potential is found by bisection on a histogram of band energies with bin width $10^{-3}E_F$. OPAHE values are quoted in $e^2/h$ per unit strain. The Berry-curvature dipole of Eq.~\eqref{eq:bcd} is evaluated on the same grids with the same smoothed $\delta$ function and is dimensionless in 2D. The $\mathcal{O}(\omega^{-2})$ corrections scale as $m_\xi=E_F(1+\xi_1+\xi_2)^2/\hbar\omega$ (a conservative bound): $m_\xi\approx0.4$ for one beam at $\xi=1.5$, $\approx0.75$ at the two-beam working point, and $m_\xi=1$ at $\mathcal{E}_1\approx6.2$~MV/cm for one beam, at $\mathcal{E}_1+\mathcal{E}_2\approx6.2$~MV/cm for two beams and at $\mathcal{E}\approx3.1$~MV/cm for $\mathcal{E}_1=\mathcal{E}_2$ (Supplementary Note~\ref{snote:regime}). For $\mu\gtrsim2E_F=40$~meV the occupied states along the $k_x$ and $k_y$ axes reach $2|\mathbf{h}|=\hbar\omega$ (interband resonance), and the expansion does not apply.
		
		\subsection*{Lattice Floquet calculation}\label{sec:lattice}
		Lengths are in units of the lattice constant $a$, energies in units of the nearest-neighbor hopping $t$, and $\hbar=e=1$. The Bloch Hamiltonian $H(\mathbf{k},t)=h_0\sigma_0+\mathbf{h}\cdot\boldsymbol{\sigma}$ of a Rashba $d$-wave AM on a square lattice under $\mathbf{A}(t)$ and a homogeneous strain $u_{ij}$ is
		\begin{subequations}\label{eq:H}
			\begin{align}
				h_0&=-2t\sum_{d=x,y}w_d\cos\theta_d-\mu\,,\\
				h_x&=-\lambda\sum_{d=x,y}w_d\sin\theta_d\,d'_y\,,\qquad h_y=\lambda\sum_{d=x,y}w_d\sin\theta_d\,d'_x\,,\\
				h_z&=J_0+J_1\big(w_x\cos\theta_x-w_y\cos\theta_y\big)\notag \\ &\quad+J_2\big(w_{x-y}\cos\theta_{x-y}-w_{x+y}\cos\theta_{x+y}\big)\,.
			\end{align}
		\end{subequations}
		The bond vectors are $\mathbf{d}\in\{\hat x,\hat y,\hat x-\hat y,\hat x+\hat y\}$, strained to $\mathbf{d}'=(1+u)\mathbf{d}$ with $u=\bigl(\begin{smallmatrix}u_{xx}&u_{xy}\\u_{xy}&u_{yy}\end{smallmatrix}\bigr)$, and the Peierls phase is $\theta_d=\mathbf{k}\cdot\mathbf{d}+\mathbf{A}(t)\cdot\mathbf{d}'$. The bond weights $w_d=\exp[-\beta(|\mathbf{d}'|-|\mathbf{d}|)]$ with $\beta=3$ mimic the dependence of the hopping on bond length (shear strain changes the lengths of the diagonal bonds to first order and the directions of the nearest-neighbor bonds, hence the Rashba directions, but not the nearest-neighbor lengths).
		
		The three systems differ only in the exchange: AM ($J_1=-0.5$, $J_2=J_0=0$), AFM ($J_1=J_2=J_0=0$) and FM ($J_0=0.5$, $J_1=J_2=0$). Near $\Gamma$, $J_1(\cos k_x-\cos k_y)\approx-\tfrac{J_1}{2}(k_x^2-k_y^2)$, so with $\hbar^2/2m_e\leftrightarrow ta^2$ the AM corresponds to $M_{1g}=-J_1/2t=0.25>0$, the sign of the continuum model (Supplementary Note~\ref{snote:sign}). The other parameters are $\lambda=0.4$ and $\mu=-3.4$ (before shifting the Fermi level). The drive is that of Eq.~\eqref{eq_A} with $c=+1$, $\mathcal{A}_2=0.55\mathcal{A}_1$ and $\phi=\psi=\pi/3$, and the Peierls amplitude is $\alpha=e\mathcal{A}_1a/\hbar=\xi k_Fa$. For a Fermi level $\Delta E$ above the band bottom $k_Fa=\sqrt{\Delta E/t}$, so $\alpha=0.2$ corresponds to $\xi\approx0.5$ at $\Delta E=0.15t$.
		
		We use Sambe space, $(H_F)_{mn}=H_{m-n}+m\hbar\omega\,\delta_{mn}$ with $H_n=T^{-1}\!\int_0^TH(t)e^{-in\omega t}dt$ from a discrete Fourier transform over 48 time points, truncated to $|m|\le N$ ($N=2$). At each $\mathbf{k}$ we keep the two Sambe eigenstates with the largest weight in the $m=0$ block as the physical Floquet bands. The Berry curvature is evaluated with the sum-over-states formula, which needs no gauge fixing,
		\begin{equation}
			\Omega_n(\mathbf{k})=-2\,\mathrm{Im}\sum_{m\neq n}\frac{\langle n|\partial_{k_x}H_F|m\rangle\langle m|\partial_{k_y}H_F|n\rangle}{(\varepsilon_n-\varepsilon_m)^2}\,,
		\end{equation}
		with the sum over all Sambe states and $\partial_kH_F$ by central difference ($dk=0.0002$). The Hall response is $S=N_k^{-2}\sum_{\mathbf{k}}\sum_{n\in\text{phys}}f(\varepsilon_n)\Omega_n(\mathbf{k})$, so $\sigma_{xy}=2\pi S\,e^2/h$ up to a sign convention, with a Fermi function at $T=0.02t$ on the Floquet bands (the prethermal assumption). 
		
		The Fermi level is set at the band bottom of the driven bands at $u=0$ plus $\Delta E$ and held fixed under strain; the $\mathbf{k}$ grid is shifted by half a step so that $\Gamma$, where the Rashba bands are degenerate, is not sampled. The shear OPAHE is $[S(u_{xy}=+\delta)-S(u_{xy}=-\delta)]/2\delta$ with $\delta=0.04$. Figure~\ref{fig:scans}(g) uses $\hbar\omega=192t$, $\alpha=0.2$, $N_k=192$ and $\Delta E$ from $-0.125t$ to $0.5t$; Supplementary Fig.~\ref{sfig:lattice} uses $N_k=96$ and $\Delta E=0.15t$ unless scanned. At fixed Fermi level the lattice response includes a contribution $(\partial\sigma_{xy}/\partial E_F)(\partial E_F/\partial u_{xy})$ from the strain-dependent shift of the light-dressed bands. 
		
		Through the strained Peierls phase, to lowest order, the tilted linear beam multiplies every nearest-neighbor term by $1-u_{xy}\langle A_xA_y\rangle$ with $\langle A_xA_y\rangle=\alpha_2^2\sin2\psi/4$, so the band bottom moves by about $0.01t$ per unit shear strain at $\alpha=0.2$. At $\hbar\omega=48t$, $\alpha=0.2$ and $\Delta E=0.15t$, holding the electron number fixed instead of the Fermi level reduces the shear OPAHE by about two orders of magnitude for the AM and the AFM and by about one order for the FM, so at fixed Fermi level the lattice response is dominated by this filling contribution. To compare line shapes with Fig.~\ref{fig:scans}(f), the energy axis of Fig.~\ref{fig:scans}(g) is converted with $t=80$~meV, for which $ta^2=\hbar^2/2m_e$ gives $a=6.9$~\AA. 
		
		This is a plotting convention, not a material estimate: with it $\hbar\omega=192t$ would be 15~eV, and what transfers to materials is the ratio $\hbar\omega/W$ (Supplementary Fig.~\ref{sfig:regime}). Convergence in $N$ and $N_k$ and the symmetry checks are given in Supplementary Note~\ref{snote:conv}.
		
		\subsection*{Exact Floquet versus Magnus in the continuum}\label{sec:exact}
		We compared the leading-order continuum results against an exact Sambe-space Floquet calculation of the same continuum Hamiltonian at fixed density (Supplementary Note~\ref{snote:exact}). Up to the working point the longitudinal EHV and the normal-strain OPAHE agree closely. The shear OPAHE and the nonlinear EHV have the same sign in both calculations; the exact shear OPAHE is larger, because of an additional $\phi$-independent term, while its $\phi$ modulation agrees with the leading-order result (Supplementary Note~\ref{snote:exact}), and the exact nonlinear EHV somewhat smaller. 
		
		The shear EHV, however, has a different sign from the Magnus result for $\xi\le1.5$ and changes sign between $\xi=1.5$ and 2, and the exact longitudinal EHV trace under CPL does not change sign at strong drive, so the sign reversal near $\mathcal{E}_1\approx6.7$~MV/cm in Fig.~\ref{fig:ehv}(c) belongs to the truncated model. We therefore regard the symmetry statements, the channel selection rules and the sizes of the longitudinal EHV, nonlinear EHV and OPAHE as established at the working point, and the sign of the shear EHV and the strong-drive trends of the effective model as model dependent.
		
		\section*{Acknowledgements}
		M.Y. thanks Libor Šmejkal for drawing his attention to the generalization to other magnetic point groups. M.Y. and J.K.F. were supported by the Department of Energy, Office of Basic Energy Sciences, Division of Materials Sciences and Engineering under Contract No. DE-FG02-08ER46542 for the formal developments, the analytical and numerical work, and writing of the manuscript. J.K.F. was also supported by the McDevitt bequest at Georgetown University. J.S. was supported by the DOE-Office of Science, DE-SC0026038, and the Deutsche Forschungsgemeinschaft (DFG, German Research Foundation) — TRR 288 – 422213477 (project A09),        
        for the initial idea and the analysis of the results.
		
		\section*{Data availability}
		The data that support the findings of this study are available from the corresponding author upon request.
		
		\section*{Code availability}
		The MATLAB codes used to generate the results are available from the corresponding author upon request.
		
		\section*{Author contributions}
		J.S. and M.Y. conceived the project. All authors developed the theory. M.Y. and J.K.F. performed the analytical and numerical calculations. All authors analyzed the results and wrote the manuscript.
		
		\section*{Competing interests}
		The authors declare no competing interests.
		
	}
	
	\bibliography{refs}

	\onecolumngrid
	\vspace{2.8cm}
	\vspace{4mm}
	\setcounter{section}{0}\setcounter{equation}{0}\setcounter{figure}{0}\setcounter{table}{0}
	\renewcommand{\thesection}{\arabic{section}}
	\renewcommand{\thefigure}{\arabic{figure}}
	\renewcommand{\thetable}{\arabic{table}}
	\renewcommand{\theequation}{S\arabic{equation}}
	\renewcommand{\theHsection}{S\arabic{section}}
	\renewcommand{\theHfigure}{S\arabic{figure}}
	\renewcommand{\theHtable}{S\arabic{table}}
	\renewcommand{\theHequation}{S\arabic{equation}}
	\renewcommand{\figurename}{Supplementary Figure}
	\renewcommand{\tablename}{Supplementary Table}
	\newcommand{\snote}[2]{\refstepcounter{section}\section*{Supplementary Note \thesection: #1}\label{#2}}
	\addtocontents{toc}{\protect\setcounter{tocdepth}{3}}
	\begin{center}
		{\large\bfseries Supplementary Information for\\ ``Optopiezo-anomalous Hall effect: Diagnosing altermagnets''}\\[4mm]
		Mohsen Yarmohammadi,$^{1}$ James K. Freericks,$^{1}$ and Jairo Sinova$^{2,3}$\\[2mm]
		{\small\itshape $^1$Department of Physics, Georgetown University, Washington DC 20057, USA\\
			$^2$Institute of Physics, Johannes Gutenberg-University Mainz, Staudingerweg 7, Mainz 55128, Germany\\
			$^3$Department of Physics, Texas A$\&$M University, College Station, Texas 77843-4242, USA}
	\end{center}
	\vspace{4mm}
	\twocolumngrid
	
	{\allowdisplaybreaks
		\vspace{1cm}
		
		\noindent Unless stated otherwise, the continuum parameters are those of Methods in the main text, \textit{Parameters, numerics and validity of the expansion} ($\hbar\omega=0.3$~eV, $E_F=20$~meV, $M_{1g}=0.8$, $\lambda=0.1$~eV\,\AA, $c=+1$, $\phi=\psi=\pi/3$, working point $\mathcal{E}_1=3.3$~MV/cm, $\mathcal{E}_2=0.55\,\mathcal{E}_1$), and the lattice parameters are those of Methods, \textit{Lattice Floquet calculation} ($\lambda=0.4t$, $\mathcal{A}_2=0.55\mathcal{A}_1$, $\phi=\psi=\pi/3$, $c=+1$, $k_BT=0.02t$, $N=2$, $\delta=0.04$). The shear OPAHE is $\partial\sigma_{xy}/\partial u_{xy}$ for symmetric strain, in $e^2/h$ per unit strain.\begin{figure*}[t]
			\centering
			\includegraphics[width=1\linewidth]{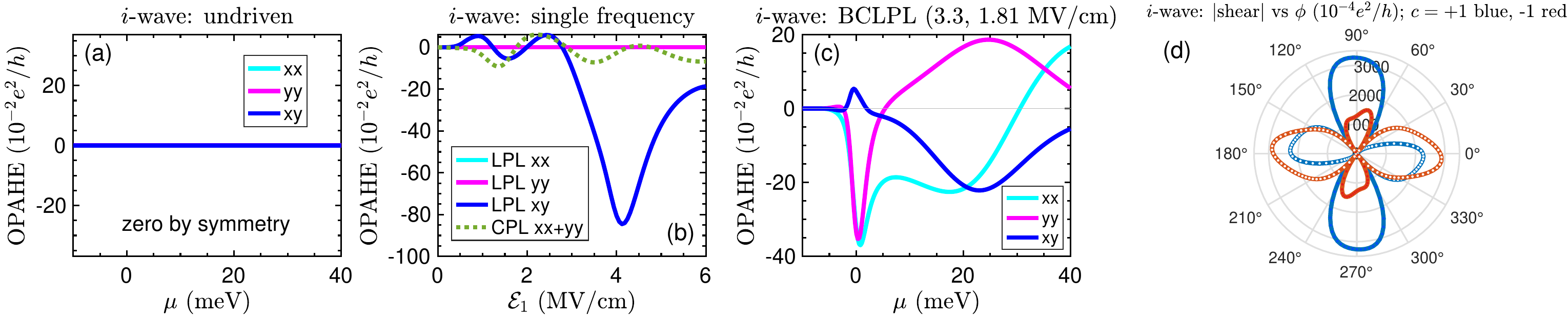}
			\caption{\color{black}\textbf{OPAHE of a 2D $i$-wave Rashba AM with out-of-plane N\'eel vector} (leading-order Floquet model, units of $e^2/h$ per unit strain; exchange $M_6k^6\sin6\theta\,e^{-k^2/\kappa^2}$ with $M_6=0.3$ and $\kappa=1.5k_F$, other parameters as in Fig.~\ref{fig:scans} of the main text). (a) Undriven, versus $\mu$: zero by symmetry ($C_{6v}$). (b) Single-frequency drive versus $\mathcal{E}_1$ at fixed density: components under LPL along $x$ and the trace under CPL ($c=+1$). (c) Components versus $\mu$ under BCLPL at $\mathcal{E}_1=3.3$~MV/cm, $\mathcal{E}_2=0.55\,\mathcal{E}_1$. (d) $|\partial\sigma_{xy}/\partial u_{xy}|$ (units of $10^{-4}\,e^2/h$) versus $\phi$ under the same drive for $c=+1$ (blue) and $c=-1$ (red); filled (open) symbols denote negative (positive) values. Same layout as Fig.~\ref{fig:gi}.}
			\label{sfig:iwave}
		\end{figure*}
		
		All results are for two-dimensional systems (monolayers or ultrathin films, $\mathbf{k}=(k_x,k_y)$, in-plane strain, light at normal incidence) with the N\'eel vector of the AM (the magnetization of the FM) perpendicular to the plane; the AFM reference has spin-degenerate bands, its opposite-spin sublattices being related by a translation or by inversion. 
		
		\snote{Higher even-parity altermagnets: $g$- and $i$-wave}{snote:gi}
		We replace the $d$-wave exchange, keeping the out-of-plane N\'eel vector, by $M_\ell f_\ell(\mathbf{k})\sigma_z$ with $f_\ell=\mathrm{Im}\,w^\ell=k^\ell\sin\ell\theta$, $w=k_x+ik_y$, for $\ell=4$ ($g$-wave, $f_4=4k_xk_y(k_x^2-k_y^2)$) and $\ell=6$ ($i$-wave, $f_6=2k_xk_y(3k_x^2-k_y^2)(k_x^2-3k_y^2)$), and keep the Rashba coupling and the drives of Eq.~\eqref{eq_A} of the main text. A pure $k^\ell$ exchange makes the lower band unbounded for $\ell>2$, so in the numerics it is multiplied by $e^{-k^2/\kappa^2}$, applied to $\mathbf{k}+e\mathbf{A}(t)/\hbar$ as well, with $\kappa=1.5k_F$, $M_4=0.4$ and $M_6=0.3$, which give a spin splitting at $k_F$ comparable to that of the $d$-wave model. The analytic results below are for $\kappa\to\infty$.
		
		\textit{Symmetry.} With this orientation $f_\ell$ is odd under the unitary mirrors $M_x$ and $M_y$, as is $\sigma_z$, so the pristine $g$-wave AM has the unitary point group $C_{4v}$ and the pristine $i$-wave AM $C_{6v}$. Both forbid $\sigma_{xy}$ and every strain derivative $\partial\sigma_{xy}/\partial u_{\gamma\delta}$, because no strain component transforms like $\sigma_{xy}$ ($\mathcal{A}_2$). Unlike the $d$-wave case, where the normal-strain components are finite and locked, all OPAHE components of a pristine $g$- or $i$-wave AM vanish. Circular light keeps $C_{4z}$ ($C_{6z}$) and allows only the trace; linear light along $x$ keeps $M_x$ and $M_y$ and allows only the shear component.
		
		\textit{Time-averaged exchange.} The zeroth-order term $\langle M_\ell f_\ell(\mathbf{k}+\tilde{\mathbf{A}}(t))\rangle$ already changes the exchange. For a linearly polarized beam $\tilde{\mathbf{A}}=\tilde{\mathcal{A}}_1\cos\tau\,(\cos\psi,\sin\psi)$, with $\tilde{\mathbf{A}}=e\mathbf{A}/\hbar$ and $\tilde{\mathcal{A}}_1=e\mathcal{A}_1/\hbar=\xi k_F$ as in the main text,
		\begin{align}\label{eq:lowering}
			\big\langle f_\ell\big(\mathbf{k}+\tilde{\mathbf{A}}\big)\big\rangle={} &\sum_{m=0}^{\ell/2}\binom{\ell}{2m}\binom{2m}{m}\frac{\tilde{\mathcal{A}}_1^{2m}}{4^m}\,k^{\ell-2m}\notag \\ {} &\times \sin\!\big[(\ell-2m)\theta+2m\psi\big]\,,
		\end{align}
		so linear light converts an $\ell$-wave exchange into a sum of $(\ell-2)$-, $(\ell-4)$-, \dots-wave components whose axes are rotated by $2m\psi$. A circularly polarized beam gives only $m=0$ and leaves the exchange unchanged. For the $g$-wave AM the leading induced term is a $d$-wave exchange $3M_4\tilde{\mathcal{A}}_1^2k^2\sin(2\theta+2\psi)$, for the $i$-wave AM a $g$-wave exchange $\tfrac{15}{2}M_6\tilde{\mathcal{A}}_1^2k^4\sin(4\theta+2\psi)$ and a $d$-wave exchange $\tfrac{45}{8}M_6\tilde{\mathcal{A}}_1^4k^2\sin(2\theta+4\psi)$. For $\psi=0$ the induced $d$-wave component is $d_{xy}$ and gives a finite shear OPAHE at zeroth order in $1/\omega$, growing as $\mathcal{E}_1^2$ at weak field. A constant exchange (FM) or none (AFM) is unchanged by Eq.~\eqref{eq:lowering}, so their shear OPAHE stays zero. For the $d$-wave AM the only induced term is the uniform mass $\tfrac{1}{2}M_{1g}\tilde{\mathcal{A}}_1^2\cos2\psi$ of Eq.~\eqref{eq:eff_blpl} of the main text; the shear OPAHE then needs the $\mathcal{O}(\omega^{-1})$ in-plane fields of the bichromatic drive.	
		
		\textit{Constant in-plane fields.} Under the BCLPL drive the $\mathcal{O}(\omega^{-1})$ constant fields contain the terms for $g$-wave
		\begin{subequations}\label{eq:gi_fields}
			\begin{align}
				\bar h_x&=-\frac{2\lambda M_4\tilde{\mathcal{A}}_1^4\tilde{\mathcal{A}}_2}{\hbar\omega}\big(\sin\phi\sin\psi+c\cos\phi\cos\psi\big)\,,\\
				\bar h_y&=\frac{2\lambda M_4\tilde{\mathcal{A}}_1^4\tilde{\mathcal{A}}_2}{\hbar\omega}\big(c\cos\phi\sin\psi-\sin\phi\cos\psi\big)\,,
			\end{align}
		\end{subequations}and $i$-wave\begin{subequations}\label{eq:gi_fields2}
			\begin{align}
				\bar h_x&=-\frac{15\lambda M_6\tilde{\mathcal{A}}_1^4\tilde{\mathcal{A}}_2^3}{2\hbar\omega}\big(\sin\phi\sin3\psi+c\cos\phi\cos3\psi\big)\,,\\
				\bar h_y&=\frac{15\lambda M_6\tilde{\mathcal{A}}_1^4\tilde{\mathcal{A}}_2^3}{2\hbar\omega}\big(c\cos\phi\sin3\psi-\sin\phi\cos3\psi\big)\,,
			\end{align}
		\end{subequations}
		plus terms of the same total order, $\propto{\mathcal{A}}_1^2{\mathcal{A}}_2^3$ ($g$) and ${\mathcal{A}}_1^2{\mathcal{A}}_2^5$ ($i$). They are of higher order in the field than the $d$-wave fields ($\propto{\mathcal{A}}_1^2{\mathcal{A}}_2$), and for the $i$-wave AM they depend on $3\psi$.
		
		The numerics confirm these rules. The pristine $g$- and $i$-wave AMs have no OPAHE, whereas the $d$-wave AM has the locked normal-strain pair. Circular light produces only a trace. Linear light along $x$ produces only a shear component, of order $10^{-1}\,e^2/h$, while the $d$-wave shear component stays zero. The bichromatic drive produces all components, and the $g$- and $i$-wave shear components then exceed the $d$-wave one by orders of magnitude. The AFM and FM shear components stay zero. For $g$- and $i$-wave AMs a single linearly polarized beam is therefore enough to separate them from AFMs at leading order, whereas in the parabolic model the $d$-wave AM needs the $\omega$--$2\omega$ interference; on the lattice a beam polarized away from the crystal axes suffices for the $d$-wave AM too (Supplementary Note~\ref{snote:scans}). The magnitudes at $\xi=1.5$ are outside the weak-field regime and depend on $\kappa$; the selection rules do not.
		
		{\color{black}The $g$-wave AM is analyzed in Fig.~\ref{fig:gi} of the main text; Supplementary Fig.~\ref{sfig:iwave} shows the same scans for the $i$-wave AM. The undriven OPAHE vanishes at every $\mu$ by $C_{6v}$ [Supplementary Fig.~\ref{sfig:iwave}(a)]; on a square $\mathbf{k}$ grid, which has only fourfold symmetry, a small residual remains, and it decreases with the grid spacing. Under LPL along $x$ the normal-strain components stay zero and the shear component is finite [Supplementary Fig.~\ref{sfig:iwave}(b)]. It is small and changes sign several times at weak drive, then grows strongly; the leading induced term, a $g$-wave exchange $\propto{\mathcal{A}}_1^2$, does not by itself give an OPAHE, so the shear component comes from the interplay of the induced $g$- and $d$-wave terms with the $i$-wave exchange. Circular light gives a trace only. Under the BCLPL drive all components are finite [Supplementary Fig.~\ref{sfig:iwave}(c)], and the shear OPAHE has period $\pi$ in $\phi$ with lobes that rotate by $90^\circ$ when the helicity is reversed, as for the $g$-wave AM [Supplementary Fig.~\ref{sfig:iwave}(d)]. A planar $i$-wave exchange requires a hexagonal lattice; we do not discuss specific $i$-wave materials and include this case to show that the conversion rule of Eq.~\eqref{eq:lowering} is general.}\begin{figure*}[t]
			\centering
			\includegraphics[width=0.8\linewidth]{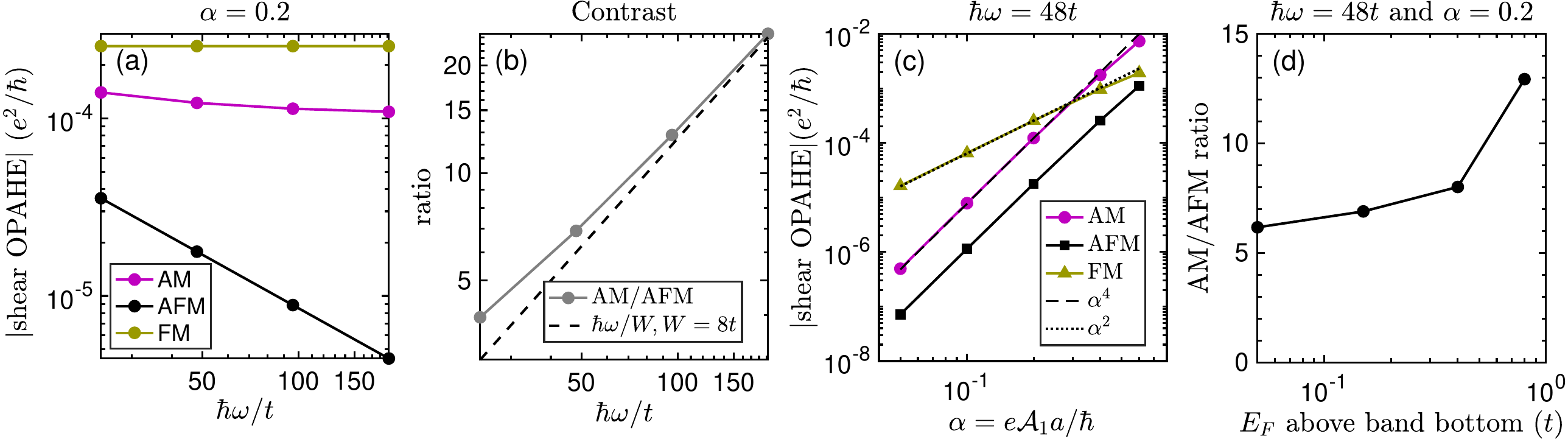}
			\caption{\textbf{Shear OPAHE from the exact lattice Floquet calculation} ($e^2/h$ per unit strain; AM $J_1=-0.5t$, AFM $J_1=0$, FM $J_0=0.5t$). (a) $|$shear OPAHE$|$ versus $\hbar\omega/t$ at $\alpha=0.2$. (b) AM/AFM ratio compared with $\hbar\omega/W$ ($W=8t$). (c) Versus $\alpha$ at $\hbar\omega=48t$; dashed and dotted lines are $\alpha^4$ and $\alpha^2$. (d) AM/AFM ratio versus the Fermi energy above the band bottom at $\hbar\omega=48t$ and $\alpha=0.2$. $\Delta E=0.15t$ in (a--c); $N_k=96$, $N=2$, $k_BT=0.02t$ throughout.}
			\label{sfig:lattice}
		\end{figure*}

		\snote{Other bichromatic drives: BLPL and BCPL}{snote:bcpl}
		For bilinearly polarized light the constant in-plane fields of Eq.~\eqref{eq:eff_blpl} of the main text (Methods) are both proportional to $\sin\phi$. Their product, and with it the shear OPAHE, therefore varies as $\sin^2\phi$, vanishes at $\phi=0,\pi$, where the drive is time-reversal symmetric, and does not change sign with $\phi$.
		
		The bicircularly polarized light and its effective Hamiltonian are given in Eq.~\eqref{eq:bcpl} of the main text (Methods), with $c'=-c$ for counter-rotating and $c'=c$ for co-rotating beams. The coefficients of the constant fields are $\zeta_x=\zeta_y=3/2$ for counter-rotating and $\zeta_x=-1/2$, $\zeta_y=1/2$ for co-rotating beams. The difference comes from the beat term $\propto\mathcal{A}_1\mathcal{A}_2$ in $(\mathbf{k}+\tilde{\mathbf{A}})^2$: for counter-rotating beams it oscillates at $\omega$ and adds to the constant fields through the $n=1$ commutator, while for co-rotating beams it oscillates at $3\omega$ and drops out at this order. We checked Eq.~\eqref{eq:bcpl} of the main text against a numerical evaluation of the $\mathcal{O}(\omega^{-1})$ commutators.
		
		Unlike a linear beam, a circular beam has no static part of $\tilde A_x^2-\tilde A_y^2$ or $\tilde A_x\tilde A_y$, so there is no exchange mass in $h_z^{\rm cir}$ of Eq.~\eqref{eq:bcpl}; only the helicity mass remains. For $M_{2g}=0$ the constant fields are $(\bar h_x,\bar h_y)=\Lambda M_{1g}(\zeta_x\sin\phi,\,c\,\zeta_y\cos\phi)$, a vector of fixed length that rotates with $\phi$. Their product, and with it the shear OPAHE, is proportional to $c\sin2\phi$; it vanishes at $\phi=0$ and $\pi/2$, has period $\pi$, reverses when both helicities are reversed, and is about an order of magnitude larger for counter-rotating than for co-rotating beams. For the FM and AFM all exchange-dependent terms vanish, as in the Methods of the main text, so the shear OPAHE is again zero.
		
		\snote{Lattice exchange: sign convention and decomposition of the AM response}{snote:sign}
		The lattice exchange of the AM is $h_z=J_1(\cos k_x-\cos k_y)$ [Eq.~\eqref{eq:H}]. Near $\Gamma$ it is $-\tfrac{J_1}{2}(k_x^2-k_y^2)$, while the continuum exchange is $\tfrac{\hbar^2}{2m_e}M_{1g}(k_x^2-k_y^2)$. With $\hbar^2/2m_e\leftrightarrow ta^2$ the two agree for $M_{1g}=-J_1/2t$, so $J_1=-0.5t$ corresponds to $M_{1g}=0.25$ with the same sign as the continuum value $M_{1g}=0.8$. We use $J_1=-0.5t$ throughout; with this choice the lattice and continuum shear OPAHE have the same line shape and sign [Fig.~\ref{fig:scans}(f,g)], although the two calculations do not share a strain vertex and the lattice response has a different origin (main text).
		
		Reversing $J_1$ is equivalent to rotating the $d$-wave axes by $90^\circ$ with the drive and the strain axes held fixed. It is not a symmetry of the driven problem, so the AM response need not simply change sign. We therefore computed both signs at $\Delta E=0.15t$, $\alpha=0.2$ and $N_k=96$ and wrote the AM response as $\mathrm{AM}(\pm|J_1|)=S_{\rm e}\pm S_{\rm o}$, with $S_{\rm e}$ and $S_{\rm o}$ even and odd in $J_1$. The two signs give responses of opposite sign and different size. The even part reproduces the AFM response ($J_1=0$) at every frequency and falls as $1/\omega$, so it is an exchange-independent background. The odd part, which is the AM-specific response, does not depend on the frequency at fixed $\alpha$. Their ratio $|S_{\rm o}/S_{\rm e}|$ therefore grows linearly with frequency and is set by $\hbar\omega/W$ ($W=8t$).
		
		The AM/AFM ratio of the main text is therefore $|1\pm S_{\rm o}/S_{\rm e}|$. For $J_1<0$ the background adds to the AM-specific part and the ratio is $1+\hbar\omega/W$, whereas for $J_1>0$ it subtracts and the ratio is $\hbar\omega/W-1$. Either way the contrast between the AM-specific response and the exchange-independent background is $\hbar\omega/W$, and the orientation dependence disappears as $\hbar\omega/W$ grows. The FM response does not depend on the frequency.

		\snote{Frequency, amplitude and filling dependence on the lattice}{snote:scans}
		Supplementary Fig.~\ref{sfig:lattice} collects the lattice scans behind the main-text section \textit{Beyond the continuum model: lattice Floquet calculation}. (a) At $\alpha=0.2$ the magnitude of the AM response decreases slightly, between $\hbar\omega=24t$ and $192t$, because the AFM-like background $S_{\rm e}$ of Supplementary Note~\ref{snote:sign} decays; the AFM response falls as $1/\omega$; and the FM response is constant at all frequencies. 
		
		All three have the same sign at this filling. (b) The AM/AFM ratio follows $\hbar\omega/W$ (dashed). (c) At fixed frequency the AM and AFM responses both scale as $\alpha^4$, so their ratio does not depend on $\alpha$, while the FM response scales as $\alpha^2$. 
		
		At strong drive the AM response exceeds the FM one. (d) The AM/AFM ratio changes only moderately over a wide range of filling and stays of the order of $\hbar\omega/W$.
		
		\textit{Optical phase and single beam.} At $\hbar\omega=48t$, $\alpha=0.2$ and $\Delta E=0.15t$ the two-color AM response does not change with $\phi$ to within 0.2\% for $\phi$ between 0 and $2\pi/3$, so it does not come from the interference of the two beams. Removing the circular beam ($\mathcal{A}_1=0$) leaves a response of the same size. With the linear beam alone the AM shear OPAHE vanishes at $\psi=0$, $\pi/4$ and $\pi/2$ and has equal magnitude and opposite sign at $\psi=\pi/8$ and $3\pi/8$, consistent with $\sin4\psi$: it is forbidden by $M_x\mathcal{T}$ and $M_y\mathcal{T}$ at $\psi=0,\pi/2$ and by the unitary diagonal mirror at $\psi=\pi/4$. The AFM response under the same beam is zero to numerical accuracy. Supplementary Fig.~\ref{sfig:single} shows the full dependence on $\psi$: the AM response follows $\sin4\psi$ closely at both fixed Fermi level and fixed density, while the AFM response vanishes at every $\psi$. At fixed density the AM response is about 70 times smaller than at fixed Fermi level, because most of the latter is the filling contribution discussed below.\begin{figure}[t]
			\centering
			\includegraphics[width=0.8\linewidth]{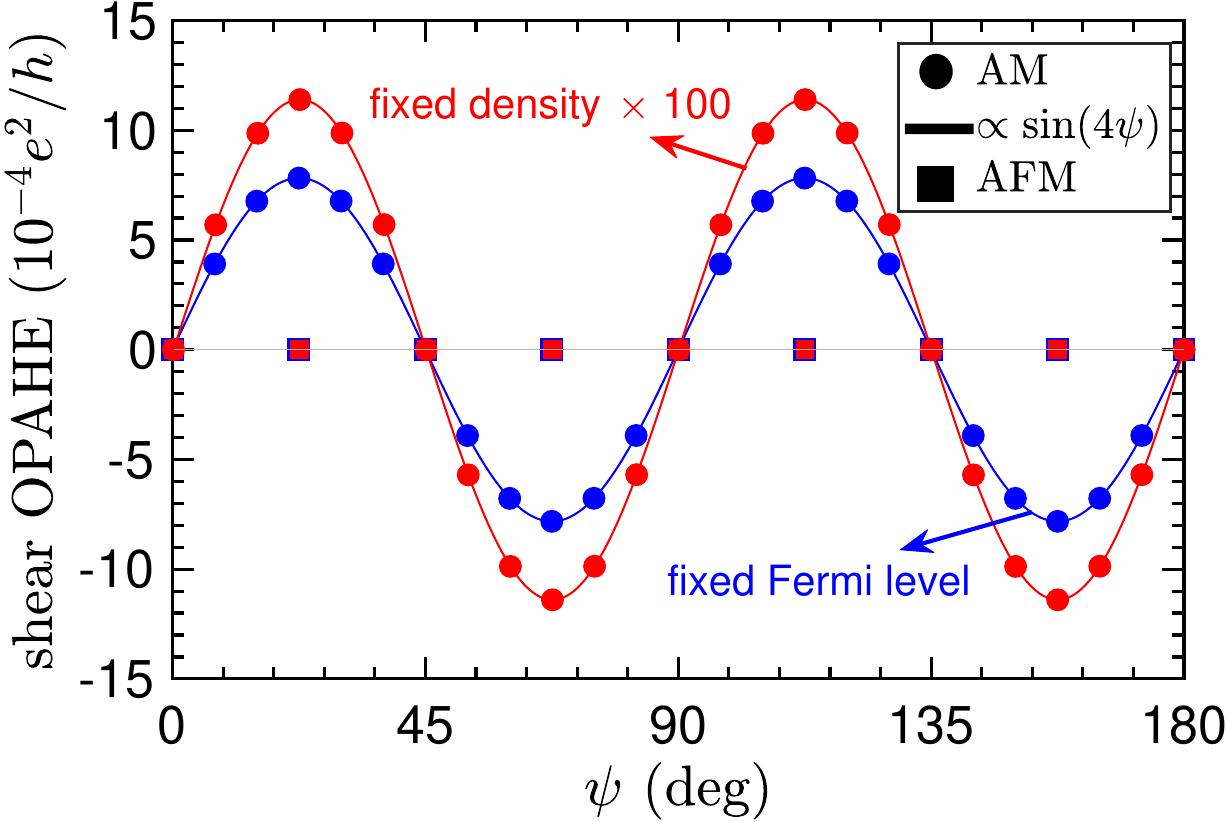}
			\caption{\textbf{Single-beam shear OPAHE on the lattice.} Shear OPAHE versus the polarization angle $\psi$ of a single linearly polarized beam ($\mathcal{A}_1=0$, amplitude $0.55\alpha$ with $\alpha=0.2$, frequency $2\omega$ with $\hbar\omega=48t$), at $\Delta E=0.15t$ and $N_k=96$. Circles: AM ($J_1=-0.5t$) at fixed Fermi level (blue) and at fixed density (red, multiplied by 100); lines: fits $\propto\sin4\psi$. Squares: AFM ($J_1=0$), zero to numerical accuracy at every $\psi$. The response vanishes at $\psi=0$ and $\pi/2$ by $M_x\mathcal{T}$ and $M_y\mathcal{T}$, and at $\psi=\pi/4$ by the diagonal mirror.}
			\label{sfig:single}
		\end{figure}
		
		\textit{AFM null under one linear beam.} A single linear beam satisfies $\mathbf{A}(T/2-t)=-\mathbf{A}(t)$. For a time-reversal-symmetric Hamiltonian this gives $\Theta H(\mathbf{k},t)\Theta^{-1}=H(-\mathbf{k},T/2-t)$, so the Floquet bands obey $\varepsilon_n(-\mathbf{k})=\varepsilon_n(\mathbf{k})$ and $\Omega_n(-\mathbf{k})=-\Omega_n(\mathbf{k})$. With an occupation that depends only on quasienergy, the Hall conductivity and every OPAHE component of the AFM then vanish at any frequency. The two-color drive with a circular fundamental has no such symmetry, which is why the two-color AFM response is finite and falls as $1/\omega$.
		
		\textit{Two-sublattice N\'eel AFM.} To check that the AFM reference without exchange splitting is representative, we repeated the lattice calculation for a checkerboard N\'eel AFM, in which nearest-neighbor hopping and Rashba coupling connect the two sublattices and a staggered exchange $J\tau_z\sigma_z$ ($\tau$: sublattice) acts on them. Its opposite-spin sublattices are related by a translation, and $\mathcal{T}$ combined with this translation takes the place of $\mathcal{T}$ in the argument above, so the single-beam null still holds at any frequency. At $\hbar\omega=48t$, $\alpha=0.2$ and $\Delta E=0.15t$, the shear OPAHE of the N\'eel AFM under one linear beam is zero to numerical accuracy for $J=0.5t$ and $2t$. Under the two-color drive it agrees with that of the reference without exchange splitting to within a few percent and falls as $1/\omega$.
		
		\textit{Fixed Fermi level versus fixed density.} The derivatives above are taken at fixed Fermi level. At the same parameters, holding the electron number fixed under strain reduces the shear OPAHE by about two orders of magnitude for the AM and the AFM and by about one order for the FM, and the residual changes little between $N_k=96$ and 144. The lattice response at fixed Fermi level is therefore dominated by the strain-induced shift of the light-dressed bands (Methods). This filling contribution accounts for the scalings above: the band shift is proportional to $\alpha^2$; in the AM the uniform mass that makes $\sigma_{xy}$ finite is a further $\alpha^2$, odd in $J_1$ and independent of $\omega$; in the AFM the only mass is the helicity mass, proportional to $\lambda^2\alpha^2/\omega$; and the FM is Hall-active without light, which gives $\alpha^2$.\begin{figure*}[t]
			\centering
			\includegraphics[width=0.8\linewidth]{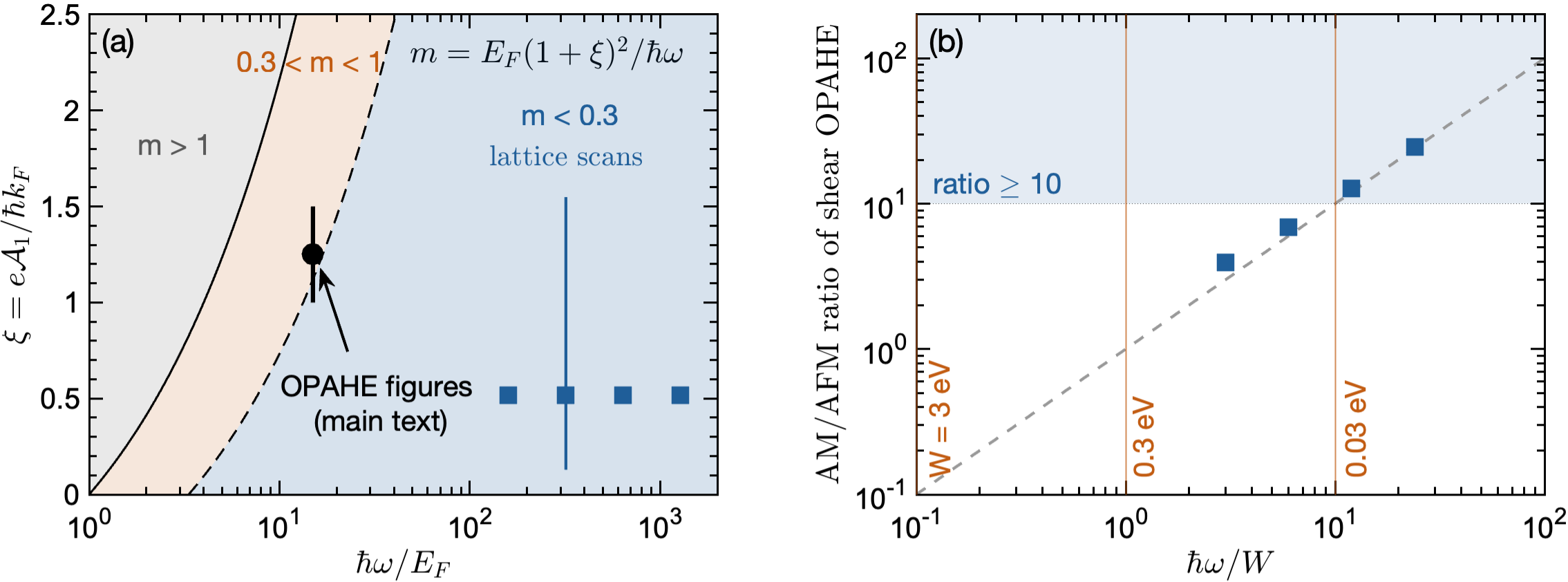}
			\caption{\textbf{Regime of validity and AM/AFM contrast.} (a) Relative size $m=E_F(1+\xi)^2/\hbar\omega$ of the $\mathcal{O}(\omega^{-2})$ corrections for a single beam, versus $\hbar\omega/E_F$ and $\xi=e\mathcal{A}_1/\hbar k_F$; solid and dashed lines are $m=1$ and $m=0.3$. Black: single-beam range $\xi=1$--1.5 of the main-text figures (with both beams $m=0.75$ at the working point). Blue: lattice scans of Supplementary Fig.~\ref{sfig:lattice} [$\alpha=0.2$ at $\hbar\omega=24t$--$192t$, and $\alpha=0.05$--0.6 at $48t$ (vertical line)]. (b) Lattice AM/AFM ratio of the shear OPAHE versus $\hbar\omega/W$; the dashed line is $\hbar\omega/W$, and the vertical lines mark $W=3$, 0.3 and 0.03~eV for $\hbar\omega=0.3$~eV.}
			\label{sfig:regime}
		\end{figure*}
		
		\snote{Convergence and lattice symmetry}{snote:conv}
		We checked convergence at $\hbar\omega=24t$, $\alpha=0.2$ and $\Delta E=0.15t$, where the Sambe truncation is most demanding. Raising the Sambe truncation from $N=1$ to $N=2$ leaves the results essentially unchanged. The absolute values converge slowly in the $\mathbf{k}$ grid and grow steadily as the grid is refined, for the AM and the AFM alike, whereas their ratio changes only slightly. We therefore quote ratios and scaling exponents, and treat absolute lattice values as indicating the order of magnitude, $10^{-3}\,e^2/h$ per unit strain with $\sigma_{xy}=2\pi S\,e^2/h$. The growth with the grid persists, and is stronger, when the temperature is doubled, so it is not caused by sampling of the Fermi contour; a likely cause is Berry curvature concentrated near $\Gamma$, where the Rashba crossing is gapped only by the small light-induced mass.
		
		With the drive off and for circular light alone ($\mathcal{A}_2=0$) the lattice keeps $M_x\mathcal{T}$ and $M_y\mathcal{T}$ (and $C_{4z}$ for the AFM and FM), and the shear OPAHE of all three systems is zero to numerical accuracy. Figure~\ref{fig:scans}(g) uses $N_k=192$. Compared with $N_k=96$, the finer grid enhances both extrema near the band bottom, while the sign change and the positions of the extrema do not move; at larger filling the change is small. The line shape of Fig.~\ref{fig:scans}(g) is therefore robust, and its amplitude near the band bottom is uncertain by tens of percent.\begin{table}[t]
			\vspace{-0.6em}\centering
			\caption{\textbf{Factorization of the phase dependence.} Shear OPAHE divided by $\bar h_x\bar h_y$, normalized by its mean over $\phi$, at the working point with $\psi=\pi/3$, for both helicities. The last column of each block gives the sign of the shear OPAHE. Mean prefactors: $\langle K\rangle_{c=+1}/\langle K\rangle_{c=-1}=4.1$.}\label{stab:phase}
			\footnotesize\setlength{\tabcolsep}{14.5pt}\renewcommand{\arraystretch}{1.6}\begin{tabular}{c|cc|cc}
				\hline\hline
				& \multicolumn{2}{c|}{$c=+1$} & \multicolumn{2}{c}{$c=-1$} \\
				$\phi$ & $K/\langle K\rangle$ & sign & $K/\langle K\rangle$ & sign \\
				\hline
				$0^\circ$ & 0.997 & $-$ & 1.07 & $-$ \\
				$30^\circ$ & 1.000 & $-$ & 1.14 & $-$ \\
				$60^\circ$ & 1.003 & $-$ & 1.07 & $+$ \\
				$90^\circ$ & 1.003 & $+$ & 0.93 & $+$ \\
				$120^\circ$ & 1.000 & $+$ & 0.86 & $-$ \\
				$150^\circ$ & 0.997 & $-$ & 0.93 & $-$ \\
				\hline\hline
			\end{tabular}
		\end{table}

		\snote{Phase dependence of the shear OPAHE}{snote:phase}
		At leading order in $1/\omega$, $M_x\mathcal{T}$ and $M_y\mathcal{T}$ are broken at the working point only by the constant in-plane fields $\bar h_x$ and $\bar h_y$ of Eq.~\eqref{eq_hxhy} in the main text. The shear OPAHE is odd under each of the two operations, so to lowest order in these fields it is $K\,\bar h_x\bar h_y$, where $K$ depends on the rest of $H_{\rm eff}$ but not on $\phi$, because $\phi$ enters $H_{\rm eff}$ [Eq.~\eqref{eq:hyb}] only through $\bar h_x$ and $\bar h_y$. Supplementary Tab.~\ref{stab:phase} tests this. For each $\phi$ we divide the computed shear OPAHE by $\bar h_x\bar h_y$ (with the $M_{1g}$-independent combinations of Eq.~\eqref{eq_hxhy}) and normalize by the mean over $\phi$. For $c=+1$ the ratio is essentially constant, and the computed nodes coincide with those of $\bar h_x\bar h_y$ [Fig.~\ref{fig:maps}(d)]. For $c=-1$ the ratio varies more, because higher powers of $\bar h_{x,y}$ matter more when the prefactor is small, but the nodes again follow $\bar h_x\bar h_y$. The prefactor is smaller for $c=-1$, since the helicity also enters the momentum-linear terms and the mass in $h_z$.
		
		The polarization angle $\psi$ enters $H_{\rm eff}$ not only through $\bar h_x\bar h_y$ but also through the mass term $e^2\mathcal{A}_2^2M_{1g}\cos2\psi/4m_e$ in $h_z$, so $K$ depends on $\psi$ and the $\psi$ dependence does not factorize. At $\phi=\pi/3$ and $c=+1$ the shear OPAHE is negative over most of the cycle, with a main lobe along $\psi=0$, a weaker one along $\pi/2$, a near-node between them and small positive lobes near $\psi\approx3\pi/4$ [Fig.~\ref{fig:maps}(e,f)]. Both $\bar h_x$ and $\bar h_y$ are proportional to $M_{1g}$ and $\lambda$, so these parameters rescale the lobes without moving the nodes.

		\snote{Berry-curvature dipole and comparison with the nonlinear Hall effect}{snote:bcd}
		We evaluate the Berry-curvature dipole $D_a$ of Eq.~\eqref{eq:bcd} of the main text in the same leading-order effective model, on the same $\mathbf{k}$ grids and at fixed density, for the $d$-wave AM ($M_{1g}=0.8$), the planar $g$-wave AM ($M_4=0.4$, $\kappa=1.5k_F$), the AFM and the FM ($M_0=0.3E_F$). $D_a$ is zero to numerical accuracy for every system under LPL and CPL and for the AFM and FM under every drive. Under the BCLPL drive it is finite only in the AMs, and larger in the $g$-wave than in the $d$-wave AM.
		
		$D_a$ is odd under $C_{2z}$. It therefore vanishes for every system without the drive, under LPL along $x$ (which keeps $C_{2z}$ up to a half-period time shift) and under CPL alone (which keeps $C_{4z}$), and it vanishes in the AFM and FM under every drive because a constant exchange keeps $C_{2z}$ at $\mathcal{O}(\omega^{-1})$. Only the $\omega$--$2\omega$ interference makes it finite. For the $d$-wave AM this is the same selection rule as for the shear OPAHE. For the $g$-wave AM it is not: under LPL along $x$ the shear OPAHE is large while $D_a=0$.
		
		Under the BCLPL drive $D_a$ is odd in the constant in-plane fields: changing $\phi\to\phi+\pi$ reverses both components exactly, whereas the shear OPAHE is unchanged. At fixed drive $D_x$ of the $d$-wave AM is largest near the band bottom, where it also changes sign, and decreases towards $\mu=E_F$, the same trend as the shear OPAHE in Fig.~\ref{fig:scans}(e,f). We have not computed $D_a$ in the exact lattice Floquet calculation, so the $\hbar\omega/W$ contrast of Supplementary Note~\ref{snote:scans} is established for the OPAHE only.
		
		At leading order $D_x$ is odd under $M_y\mathcal{T}$ only and $D_y$ under $M_x\mathcal{T}$ only, so $D_x\propto\bar h_y$ and $D_y\propto\bar h_x$. At the working point with $\psi=\pi/3$ and $c=+1$, $D_y$ vanishes at $\phi\approx74^\circ$, where $\bar h_x=0$, and $D_x$ at $\phi\approx131^\circ$, where $\bar h_y=0$; these are the two nodes of the shear OPAHE in this half-period.
		
		\snote{Magnetic point groups and generalization}{snote:sym}
        The Hall conductivity $\sigma_{xy}$ transforms like the out-of-plane magnetization $M_z$, an axial vector that is odd under $\mathcal{T}$, and the strain $u_{\gamma\delta}$ is a polar, $\mathcal{T}$-even symmetric tensor. The OPAHE tensor $\partial\sigma_{xy}/\partial u_{\gamma\delta}$ therefore has the symmetry of the piezomagnetic tensor $\Lambda_{z,\gamma\delta}$ ($M_z=\Lambda_{z,\gamma\delta}u_{\gamma\delta}$). For the in-plane components the rules are: $C_{2z}$ allows all of them; $C_{4z}$ requires $xx=yy$ and $xy=0$; a vertical mirror $M_x$ or $M_y$ forces $xx=yy=0$ and allows $xy$; a diagonal mirror forces $xx=-yy$ and $xy=0$; and a primed operation ($g\mathcal{T}$) gives the opposite constraint to $g$. In particular $C_{4z}\mathcal{T}$ forces $xx=-yy$, $M_{x,y}\mathcal{T}$ force $xy=0$, and $\mathcal{T}$ or $C_{2z}\mathcal{T}$ forbid every component.
        
        Under a periodic drive the relevant group is the intersection of the magnetic point group $G$ of the crystal with the group $G_{\rm light}$ of operations that leave $\mathbf{A}(t)$ invariant up to a time shift. Circularly polarized light keeps the rotations and turns the vertical mirrors into $M\mathcal{T}$ ($4m'm'$ for a square lattice). A linear beam at angle $\psi$ keeps $C_{2z}$, the mirrors along and perpendicular to its polarization and $\mathcal{T}$, each combined with a half-period shift. The BCLPL drive of Eq.~\eqref{eq_A} keeps only the identity for generic $\phi$ and $\psi$. Supplementary Tab.~\ref{stab:sym} lists the resulting groups and the allowed components; they reproduce Tab.~\ref{tab1} of the main text and Fig.~\ref{fig:gi}.\begin{table}[t]
				\vspace{-0.6em}\centering
				\caption{\textbf{Symmetry-allowed OPAHE components.} $G\cap G_{\rm light}$: magnetic point group of the driven system. Normal: $xx$, $yy$ components (Trace: $xx=yy$; Locked: $xx=-yy$; Unlocked: neither). Shear: $xy$. $^\ast$Allowed by symmetry; zero in the parabolic continuum model at leading order and finite on the lattice (Supplementary Fig.~\ref{sfig:single}).}\label{stab:sym}
				\footnotesize\setlength{\tabcolsep}{0.85pt}\renewcommand{\arraystretch}{1.4}\begin{tabular}{l|l|c|c|c}
					\hline\hline
					System ($G$) & Drive & $G\cap G_{\rm light}$ & Normal & Shear \\
					\hline
					$d$-wave AM ($4'm'm$) & none & $4'm'm$ & Locked & 0 \\
					& CPL & $m'm'2$ & Unlocked & 0 \\
					& LPL along $x$ & $m'm'2$ & Unlocked & 0 \\
					& LPL at $\psi=\pi/4$ & $mm2$ & Locked & 0 \\
					& LPL at generic $\psi$ & $2$ & Unlocked & finite$^\ast$ \\
					& BCLPL & $1$ & Unlocked & finite \\
					\hline
					$g$-wave AM ($4mm$) & none & $4mm$ & 0 & 0 \\
					& CPL & $4$ & Trace & 0 \\
					& LPL along $x$ & $mm2$ & 0 & finite \\
					\hline
					$i$-wave AM ($6mm$) & none & $6mm$ & 0 & 0 \\
					& LPL along $x$ & $mm2$ & 0 & finite \\
					\hline
					FM ($4m'm'$) & none & $4m'm'$ & Trace & 0 \\
					AFM ($\ni\mathcal{T}\tau$ or $\mathcal{PT}$) & any $\mathcal{T}$-even drive & $\ni\mathcal{T}$ & 0 & 0 \\
					\hline\hline
				\end{tabular}
		\end{table}
        
        Two statements are general. First, the AFM group contains $\mathcal{T}$ combined with a translation or with inversion, both of which act trivially on $\sigma_{xy}$ and $u_{\gamma\delta}$; under any drive that keeps $\mathcal{T}$ up to a time shift, such as a single linearly polarized beam, every OPAHE component of the AFM vanishes exactly, for an occupation that depends only on the quasienergy (Supplementary Note~\ref{snote:scans}). Second, inversion acts trivially on both tensors, so the rules are the same for centrosymmetric layers; spin-orbit coupling, here of Rashba form, is needed only to give the bands a Berry curvature. An in-plane N\'eel vector keeps $C_{2z}\mathcal{T}$, which forbids all components until the drive breaks it, and a $d_{xy}$ exchange exchanges the roles of the normal and shear components. For bulk AMs the same construction applies to $\partial\sigma_{ij}/\partial u_{kl}$ with the three-dimensional magnetic point group; where that group already allows an AHE, as in RuO$_2$ with a tilted N\'eel vector or in MnTe, the OPAHE is a quantitative rather than a null test.
		
		\snote{Regime of validity and the AM/AFM contrast}{snote:regime}
		The relative size of the $\mathcal{O}(\omega^{-2})$ corrections to the continuum effective Hamiltonian is bounded by $m=E_F(1+\xi_1+\xi_2)^2/\hbar\omega$, with $\xi_i=e\mathcal{A}_i/\hbar k_F$ (Methods, \textit{Parameters, numerics and validity of the expansion}). 
		
		Supplementary Fig.~\ref{sfig:regime}(a) maps $m=E_F(1+\xi)^2/\hbar\omega$ for a single beam of strength $\xi$. The black symbol marks the single-beam range used in the main text; with the second beam included the working point stays below $m=1$. The field maps of Figs.~\ref{fig:scans}(b--d), \ref{fig:maps}(a--c) and \ref{fig:ehv}(b--d) extend beyond $m=1$ and there show trends of the effective model only. The lattice scans (blue) lie at much larger $\hbar\omega/E_F$, deep in the regime $m<0.3$.	
		Supplementary Fig.~\ref{sfig:regime}(b) shows the lattice AM/AFM ratio versus $\hbar\omega/W$. A large contrast needs $\hbar\omega$ well above the bandwidth. For a mid-infrared pump (vertical lines) this means a narrow-band or low-density metal; when $W$ is comparable to $\hbar\omega$ the contrast is of order one, and for a wide band the AFM-like background dominates.

		\snote{Exact Floquet versus Magnus in the continuum model}{snote:exact}
		We tested the leading-order continuum results against an exact Sambe-space Floquet calculation of the same continuum Hamiltonian, Eq.~\eqref{eq:Ht} ($\hbar\omega=0.3$~eV, $\mathcal{E}_2=0.55\,\mathcal{E}_1$, $\phi=\psi=\pi/3$, fixed density). The exact Floquet bands are identified by their weight in the $m=0$ sector, which is close to one up to the working point and drops at stronger drive, where the identification eventually fails.
		
		Up to the working point the longitudinal EHV and the normal-strain OPAHE agree closely. The shear OPAHE has the same sign and is several times larger in the exact calculation; because the response is of second order in $1/\omega$ while $H_{\rm eff}$ is truncated at first order, the leading-order values in the main text are not a controlled estimate of its size. 
		To see where the difference comes from, we scanned the optical phase in both calculations at the working point ($\psi=\pi/3$, $c=+1$). Both responses have period $\pi$, and their $\cos2\phi$ and $\sin2\phi$ components agree to within about 10\%, and to within a few percent at $\xi=1$ or at $\hbar\omega=30E_F$, so the interference fingerprint of Eq.~\eqref{eq_hxhy} survives beyond leading order. The exact response contains in addition a $\phi$-independent term that reverses with $c$, vanishes for $\psi=0$ and decays faster than $1/\omega^2$. At the working point it is comparable to the modulation, accounts for most of the larger exact value and removes the zero crossings in $\phi$. For $\psi=0$ the exact and leading-order responses agree to within 10\% and both vanish at $\phi=0$ and $\pi/2$. With the circular beam removed, the exact single-beam response is about 3\% of the two-color one, so in the continuum model the single off-axis beam is a small correction. 
		The nonlinear EHV has the same sign and a somewhat smaller magnitude. The shear EHV, however, has the opposite sign to the Magnus result at moderate drive and changes sign at stronger drive, and it grows more slowly with the field than the Magnus result. 
		
		The exact longitudinal EHV trace under CPL stays negative at strong drive, so the sign reversal in Fig.~\ref{fig:ehv}(c) belongs to the truncated model. We therefore regard the symmetry statements, the channel selection rules and the sizes of the longitudinal EHV, nonlinear EHV and OPAHE as established at the working point, and the sign of the shear EHV and the strong-drive trends of the effective model as model dependent.

	}
\end{document}